%% file: main.tex
\documentclass[twoside,leqno,twocolumn]{article}

\usepackage[letterpaper]{geometry}

\usepackage{siamproceedings}

\usepackage[T1]{fontenc}
\usepackage{cite}
\usepackage{amsfonts}
\usepackage{graphicx}
\usepackage{epstopdf}
\usepackage{enumitem}
\usepackage{thmtools}
\usepackage{algorithm,algpseudocode}

\usepackage{amsfonts,amssymb,booktabs,needspace,comment,optidef}
\newcommand{\Greedy}{\mathrm{Greedy}}
\newcommand{\grdy}{{\sc Greedy}}
\newcommand{\lgrdy}{{\sc LGreedy}}
\newcommand{\gurobi}{{\sc Gurobi}}
\newcommand{\gpec}{{\sc Gpec}}
\newcommand{\ind}{\mathbf{1}}

\ifpdf
  \DeclareGraphicsExtensions{.eps,.pdf,.png,.jpg}
\else
  \DeclareGraphicsExtensions{.eps}
\fi

\newsiamremark{remark}{Remark}
\newsiamremark{hypothesis}{Hypothesis}
\crefname{hypothesis}{Hypothesis}{Hypotheses}
\newsiamthm{claim}{Claim}

\usepackage{amsopn}

\begin{document}

\title{\Large Algorithms and Applications of Quota-Benefit $f$-Edge Cover Problem}
   \author{S M Ferdous\thanks{University of North Carolina at Charlotte (\email{sferdou1@charlotte.edu}, \email{bdas3@charlotte.edu}).}
   \and Bholanath Das\footnotemark[1]   } 

\date{}

\maketitle


\fancyfoot[R]{\scriptsize{Copyright \textcopyright\ 2027 by SIAM\\
Unauthorized reproduction of this article is prohibited}}





\input{abstract}
\input{introduction}

\input{related-work}

\input{alog-proof}

\input{experiments}
\input{classification}
\input{conclusion}
\bibliographystyle{siamplain}
\bibliography{references}
\clearpage
\typeout{MAIN-PAPER-PAGES: \number\numexpr\value{page}-1\relax}
\appendix
\input{appendix-proof}
\input{appendix-pseudocode}
\input{appendix_optimization}
\input{appendix_settings}
\end{document}

%% file: abstract.tex
\begin{abstract}
We study the Quota-Benefit $f$-Edge Cover (QbEC) problem, a generalization of minimum-cost $f$-edge cover that allows partial satisfaction of vertex degree requirements. Given an undirected graph $G(V,E)$, each vertex $v$ has a positive benefit $b_v$ and an integer degree requirement $f_v$, and each edge has a positive cost. A selected subgraph $H$ earns benefit $b_v\min\{1,\deg_H(v)/f_v\}$ at vertex $v$. For a fraction $\alpha\in(0,1]$, the objective is to minimize total edge cost while obtaining at least $\alpha\sum_{v\in V}b_v$ benefit. When $\alpha=1$, QbEC recovers minimum-cost \(f\)-edge cover.

We show that the benefit function is monotone and submodular, and we analyze a natural greedy algorithm within Wolsey's submodular set cover framework [Wolsey, 1982]. Defining $a_v=b_v/f_v$, $a_{\min}=\min_v a_v$, and $a_{\max}=\max_v a_v$, we obtain an approximation factor of $2+\ln(2a_{\max}/a_{\min})$, valid for arbitrary positive real benefits.

We implement the standard greedy algorithm and a lazy greedy version, and compare them against the optimal mixed-integer linear program implementation using Gurobi. We also implement a generalized partial edge cover algorithm of [Parekh, 2008], a special case of QbEC. Lazy greedy achieves speedups of up to several orders of magnitude over the baselines. On instances solved to optimality by Gurobi, its solution cost is within 7.5\% of the optimum.

We also apply QbEC to constructing sparse graphs for semi-supervised classification. Graphs are constructed from vertex features alone, excluding any supplied network edges. Preliminary experiments show that selected QbEC configurations achieve higher classification accuracy than standard and mutual $k$-nearest-neighbor constructions at comparable edge counts across standard graph learning datasets. 
\end{abstract}

%% file: introduction.tex
\section{Introduction}
\label{sec:introduction}

The minimum weight edge cover problem is one of the most fundamental combinatorial optimization problems; it asks for a subgraph with minimum total cost (the sum of edge weights) such that each vertex has at least one incident edge in the subgraph. This problem can be polynomially reduced to maximum weight matching~\cite{schrijver2003combinatorial}, and thus belongs to the class of polynomially solvable problems. One generalization is when each vertex $v$ needs to be covered by at least $f_v$\footnote{In the literature this is also denoted by $b_v$, which conflicts with our benefit function notation.} edges in the subgraph, which is called the minimum weight $f_v$-edge cover problem. This generalization also reduces polynomially to maximum weight $f^\prime_v$-matching, where $f^\prime_v = \textrm{degree(v)}-f_v$~\cite{schrijver2003combinatorial}. However, optimal algorithms for both problems are expensive, so practical implementations mostly rely on approximation approaches. See~\Cref{sec:related-work} for a brief related work on the approximation approaches and this survey~\cite{pothen2019approximation} for a more detailed exposition.

This paper considers the Quota-Benefit $f$-edge cover problem (QbEC), a natural generalization of the minimum weight $f_v$-edge cover problem, where, in addition to edge costs and degree requirements $f_v$, we have a positive benefit value for each vertex $v$. A vertex provides $b_v$ benefit if it is covered by at least $f_v$ edges in the subgraph; otherwise, the benefit is proportional to the coverage. The total benefit of the subgraph is the summation of the individual benefits of the vertices. Given a fraction $\alpha \in (0,1]$, we set a quota of desired benefit as $Q = \alpha\ \sum_v b_v$, i.e., the $\alpha$ fraction of the total achievable benefits. Our goal is to select a subgraph that minimizes total edge cost, provided the selected subgraph's benefit is at least $Q$. This problem is NP-hard because a special version of QbEC, where each vertex has unit degree requirements, is NP-hard~\cite{parekh2008partial}.

We study efficient algorithms, their implementations, and applications of the QbEC problem. From the algorithmic side, we show that the total benefit function is monotone submodular, which makes the QbEC problem a special case of the \emph{submodular cover problem}, that has been studied extensively in the literature~\cite{wolsey1982analysis,wan2010greedy,iyer2013submodular,gupta2020fully,mirzasoleiman2015distributed}. We analyze a greedy algorithm for QbEC within the submodular cover framework and show that the approximation ratio of the greedy algorithm is at most $2+\ln(2a_{\max}/a_{\min})$, where $a_v=b_v/f_v$ is the atomic benefit of vertex $v$, $a_{\min}=\min_{v\in V}a_v$, and $a_{\max}=\max_{v\in V}a_v$.  We also developed an accelerated lazy version of the greedy algorithm, thanks to the submodularity connection that retains the same approximation guarantee while being empirically several orders of magnitude faster than the standard greedy approach. We implemented both versions and compared them against the exact mixed integer linear programming (MILP) formulation and the partial edge cover approaches due to Parekh~\cite{parekh2008partial} on graph benchmarks from the SuiteSparse collection~\cite{davis2011collection}. Our results show that lazy greedy consistently finds near-optimal solutions, substantially outperforms the MILP and Parekh's LP Rounding baselines in running time, and scales to graphs with billions of edges.

We consider two applications of QbEC: resource allocation and graph construction for semi-supervised learning. For resource allocation, consider a bipartite graph whose two vertex sets represent users and compatible resources, with each edge representing a feasible assignment. User $v$ requests up to $f_v$ resources and receives benefit $b_v$ when this request is fully satisfied; a partial assignment earns proportional benefit. Each assignment incurs a positive cost that may depend on both the user and the resource. Because the requests are service targets rather than mandatory constraints, some users may be partially served or left unserved. The objective is to select a minimum-cost set of assignments whose total realized benefit reaches a prescribed quota.

A second application arises in graph construction for semi-supervised learning, for which we have shown experimental results in~\Cref{sec:classification}. Here, our goal is to construct a graph from a dataset with very few labels. Graph-based semi-supervised learning uses relationships between observations to learn from a small set of labeled examples. A graph is constructed from the data, and a method such as label propagation or a graph neural network uses its edges to exchange information between observations. The most popular graph construction approaches are variants of $k$-nearest neighbors ($k$-NN), in which, for each vertex, the $k$ most similar neighbors are selected based on feature similarity (or distance). $k$-NN can be thought of as a solution to minimum weight $k$-edge cover problem, for which it provides 2-approximation~\cite{ferdous2018new,pothen2019approximation}. Although $k$-NN is one of the widely used approaches for constructing graphs, it suffers from ``hub'' formation that may be detrimental for the downstream task~\cite{jebara2009graph}. We investigate QbEC as an alternative graph construction approach that refines a candidate nearest-neighbor graph and show that, under a similar edge budget, QbEC has the potential to provide better constructed graphs than standard and more advanced $k$-NN graph constructions. 

We highlight our key contributions as follows.
\begin{itemize}[leftmargin=*, nosep]
    \item We introduce the Quota-Benefit $f$-Edge Cover (QbEC) problem that generalizes the minimum weight $f$-edge cover problem and a special case of the linear cost submodular cover problem.
    \item Utilizing the greedy framework of the submodular cover problem, we developed and analyzed a greedy algorithm and a lazy greedy implementation.
    \item We implemented both versions of our algorithm and compared them against the exact MILP formulation and an approximation approach developed for the generalized partial edge-covering problem~\cite{parekh2008partial}. Our lazy greedy implementation is, in general, orders of magnitude faster than the greedy, MILP, and partial edge-covering algorithms, while retaining closeness to the optimum. 
    \item We show a preliminary application in graph construction for semi-supervised learning, where we use QbEC as a sparsification approach on a candidate nearest-neighbor graph for ML datasets. Under a similar edge budget, QbEC often provides better classification accuracy than standard nearest-neighbor-based edge construction approaches.
\end{itemize}

%% file: related-work.tex
\section{Related Work}
\label{sec:related-work}
\paragraph{\textbf{Submodular Cover Problem.}}
QbEC problem is a special case of the submodular covering problem, first studied in the seminal work of Wolsey~\cite{wolsey1982analysis}. Wolsey analyzed the greedy algorithm for the general set cover setting and provided several approximation guarantees. Our analysis focuses on the case where the underlying set system is represented by a graph, and we show that it may yield stronger results than the standard analysis (\Cref{remark:Wolsey}).  A primal-dual analysis followed in~\cite{fujito1999approximation}. The initial study assumed a linear cost function, which has since been generalized to a submodular cost function~\cite{wan2010greedy,iyer2013submodular}. Recent approaches for general submodular cover include distributed algorithms~\cite {mirzasoleiman2015distributed}, online~\cite{gupta2020online}, and dynamic approaches~\cite{gupta2020fully}. 

\paragraph{\textbf{Edge covering problem}.} The QbEC problem reduces to min weight $f$-edge cover, when $\alpha=1$. Min-weight edge cover and $f$-edge cover can be reduced to maximum weight matching, which makes them polynomially solvable~\cite{schrijver2003combinatorial}. The optimal algorithms are expensive, so most of the recent algorithms focus on approximation approaches. An almost linear-time $(1+\epsilon)$-approximation algorithm is developed in~\cite{huang2022approximate}. Khan et al. developed and implemented, in parallel and distributed memory, a 2-approximation approach for $f$-edge cover and showed an application in data anonymization~\cite{ferdous2018parallel,khanadaptiveanonbedgecover}, and Ferdous et al. developed and implemented a primal-dual algorithm which provides a 3/2-approximation guarantee~\cite{ferdous2018new}.

The closest related work is the generalized partial edge cover problem introduced by Parekh~\cite{parekh2008partial}. The generalized partial edge cover assumes $f_v=1$, for every vertex $v$. The problem is shown to be NP-complete, and they developed an LP-based rounding algorithm. We implemented Parekh's algorithm for our experimentation; a more detailed description appears in Section~\ref{sec:gpec}.

\paragraph{\textbf{Graph Construction for ML.}}
Graph-based semi-supervised learning (GSSL) has been introduced in~\cite{DBLP:conf/icml/BlumC01,zhu2003semi}. GSSL consists of two steps: constructing a graph from the dataset and inferring on the constructed graph. For graph construction, the most popular and scalable approaches are the $k$-nearest neighbor and their variants~\cite{van2020survey,Ozaki+CoNLL11}. There are several inference approaches discussed in the literature~\cite{Subramanya14}, mostly improving upon the label propagation algorithm~\cite{zhu2003semi}. 
Recent GSSL approaches focus on \emph{graph structure learning}, treating  the graph itself as a quantity to be inferred or learned~\cite{franceschi2019learning,chen2020iterative,fatemi2021slaps,liu2022towards}. We aim here to demonstrate the applicability of the QbEC problem to graph construction; for this reason, we compare our approach with the widely used $k$-NN construction and the mutual $k$-NN~\cite{Ozaki+CoNLL11}.

%% file: alog-proof.tex
\section{Problem Definition}
\label{sec:problem}
\begin{table}[t]
\centering
\caption{Notation used throughout the paper.}
\label{tab:notation}
\small
\begin{tabular}{@{}ll@{}}
\toprule
Symbol & Meaning \\
\midrule
$G=(V,E)$; $n$, $m$ & input graph; $n=|V|$, $m=|E|$ \\
$\delta(v)$, $d_G(v)$ & edges incident on $v$; degree of $v$ in $G$ \\
$c_e>0$ & cost of edge $e$ \\
$b_v>0$ & benefit of vertex $v$ \\
$f_v$ & degree requirement, $1\le f_v\le d_G(v)$ \\
$F$ & uniform cap on $f_v$. \\
$S$; $d_S(v)$ & selected edge set; degree of $v$ in $(V,S)$ \\
$a_v=b_v/f_v$ & atomic benefit of $v$ \\
$a_{\min}$, $a_{\max}$ & $\min_v a_v$, $\max_v a_v$ \\
$D$ & $\max_{\{u,v\}\in E}(a_u+a_v)$ \\
$U(S)$; $B$ & total benefit; $B=\sum_v b_v$ \\
$\alpha$; $Q=\alpha B$ & quota fraction; benefit quota \\
$Z(S)$ & truncated utility $\min\{U(S),Q\}$ \\
$\Delta_e Z(S)$ & marginal gain $Z(S\cup\{e\})-Z(S)$ \\
\bottomrule
\end{tabular}
\end{table}

Let $G=(V,E)$ be an undirected graph. We assume $n \coloneq |V|$, and $m \coloneq |E|$. Each edge $e\in E$ has a
positive cost $c_e>0$. Each vertex $v\in V$ has a positive benefit
$b_v>0$ and an integer degree requirement $f_v\geq 1$. For an edge set $S\subseteq E$, let
$
    d_S(v) := |S\cap\delta(v)|
$
denote the degree of $v$ in the selected subgraph $H=(V,S)$, where
$\delta(v)$ is the set of edges incident on $v$. We assume
that $f_v\leq d_E(v)$ for every $v\in V$.  The benefit earned
at vertex $v$ is
$$
    U_v(S)
    :=
    b_v\min\left\{\frac{d_S(v)}{f_v},1\right\}
    =
    \frac{b_v}{f_v}\min\{d_S(v),f_v\}.
$$
Thus, each of the first $f_v$ selected edges incident on $v$
contributes $b_v/f_v$ units of benefit, while additional incident
edges contribute no further benefit at $v$.

The total benefit of $S$ is
$
    U(S)
    :=
    \sum_{v\in V} U_v(S)
    =
    \sum_{v\in V}
    b_v\min\left\{\frac{d_S(v)}{f_v},1\right\}.
$
Let
$
    B := \sum_{v\in V}b_v
$
be the maximum attainable benefit, and let $\alpha\in(0,1]$ be a
prescribed quota fraction. The corresponding benefit quota is
$
    Q := \alpha B.
$

\begin{definition}[Quota-Benefit $f$-Edge Cover]
Given $G=(V,E)$, edge costs $\{c_e\}_{e\in E}$, vertex benefits
$\{b_v\}_{v\in V}$, degree requirements
$\{f_v\}_{v\in V}$, and a quota fraction
$\alpha\in(0,1]$, the \emph{Quota-Benefit $f$-Edge Cover}
problem is
$$
    \min_{S\subseteq E}
    \left\{
        c(S):=\sum_{e\in S}c_e
        \;\middle|\;
        U(S)\geq \alpha\sum_{v\in V}b_v
    \right\}.
$$
Any edge set satisfying the benefit constraint is called a feasible
quota-benefit $f$-edge cover.
\end{definition}

When $\alpha=1$, the quota can be met only if every vertex earns its full
benefit, so feasibility is exactly the condition $d_S(v)\geq f_v$ for every
$v\in V$. Thus, QbEC reduces to the minimum-cost $f$-edge cover problem.
We show the notations throughout the paper in Table~\ref{tab:notation}.

\subsection{Mixed-Integer Linear Programming Formulation}

An equivalent mixed-integer linear programming formulation introduces
a binary variable $x_e$ indicating whether edge $e$ is selected and a
continuous variable $y_v$ representing the number of credited
incident edges at vertex $v$:

\begin{mini}
    {}
    {\sum_{e\in E} c_e x_e}
    {\label{eq:qbec_milp}}
    {}
    \addConstraint{0\leq y_v}
    {\leq f_v}
    { \quad\forall v\in V}
    \addConstraint
        {y_v}
        {\leq \sum_{e\in\delta(v)} x_e}
        { \quad\forall v\in V}
    \addConstraint
        {\sum_{v\in V}\frac{b_v}{f_v}y_v}
        {\geq \alpha\sum_{v\in V}b_v}
        {}
    \addConstraint
        {x_e}
        {\in \{0,1\}}
        {\quad\forall e\in E}
\end{mini}

\subsection{Submodularity of the Utility Function}

For a set function $F:2^E\rightarrow \mathbb{R}$, the marginal gain of
an edge $e\notin S$ with respect to an edge set $S\subseteq E$ is
defined as
$
\Delta_e F(S):=F(S\cup\{e\})-F(S).
$
A set function $F$ is submodular if it satisfies the diminishing
returns property: for every $A\subseteq B\subseteq E$ and every
$e\in E\setminus B$,
$
\Delta_e F(A)\geq \Delta_e F(B).
$
Furthermore, $F$ is monotone if
$
F(A)\leq F(B)
$
for every $A\subseteq B\subseteq E$.

Recall that the total benefit of an edge set $S$ is
$$
U(S)
=
\sum_{v\in V}
\frac{b_v}{f_v}\min\{d_S(v),f_v\}.
$$

We now prove that $U(S)$ is a monotone submodular function.
\begin{lemma}
\label{lem:utility_submodular}
The benefit function $U:2^E\rightarrow\mathbb{R}_{\geq 0}$ is
normalized, monotone, and submodular.
\end{lemma}
\begin{proof}
For convenience, define the \emph{atomic benefit} of vertex $v$ as
$
a_v:=\frac{b_v}{f_v}.
$
Thus, each of the first $f_v$ selected edges incident on $v$ contributes $a_v$ units of utility.
Clearly, $U(\emptyset)=0$, so $U$ is normalized. Consider an edge
$e=\{u,v\}\notin S$. Adding $e$ increases the degrees of exactly its
two endpoints by one. Therefore, its marginal utility is
\begin{align}
\Delta_e U(S)
&=
U(S\cup\{e\})-U(S) \nonumber\\
&=
a_u\mathbf{1}\{d_S(u)<f_u\}
+
a_v\mathbf{1}\{d_S(v)<f_v\},
\label{eq:utility_marginal}
\end{align}
where $\mathbf{1}\{\cdot\}$ denotes the indicator function.

Because $a_u,a_v>0$, Equation~\eqref{eq:utility_marginal} shows that
$\Delta_e U(S)\geq 0$ for every $S\subseteq E$ and every
$e\notin S$. Hence, $U$ is monotone.

Now consider edge sets $A\subseteq B\subseteq E$ and an edge
$e=\{u,v\}\in E\setminus B$. Since $A\subseteq B$, for each endpoint
$w\in\{u,v\}$ we have
$
d_A(w)\leq d_B(w).
$
Consequently,
$$
\mathbf{1}\{d_A(w)<f_w\}
\geq
\mathbf{1}\{d_B(w)<f_w\}.
$$
Applying this inequality to both endpoints of $e$ gives
\begin{align}
\Delta_e U(A)
&=
a_u\mathbf{1}\{d_A(u)<f_u\}
+
a_v\mathbf{1}\{d_A(v)<f_v\} \nonumber\\
&\geq
a_u\mathbf{1}\{d_B(u)<f_u\}
+
a_v\mathbf{1}\{d_B(v)<f_v\} \nonumber\\
&=
\Delta_e U(B).
\end{align}
Thus, the marginal utility of an edge cannot increase as the selected
edge set grows. Therefore, $U$ is submodular.
\end{proof}

We now formulate QbEC as a submodular cover problem~\cite{wolsey1982analysis}, by defining the utility truncated at the quota $Q$ as
$
Z(S):=\min\{U(S),Q\}.
$
The marginal gain of an edge under the truncated utility is
$$
\Delta_e Z(S):=Z(S\cup\{e\})-Z(S).
$$
Equivalently,
$$
\Delta_e Z(S)
=
\begin{cases}
\min\{\Delta_e U(S),Q-U(S)\}, & U(S)<Q,\\
0, & U(S)\geq Q.
\end{cases}
$$
We can show (see appendix for proof of Lemma~\ref{lem:truncated_utility_submodular}) that this truncated version is also a monotone submodular function.
\begin{lemma}
\label{lem:truncated_utility_submodular}
The truncated utility function $Z$ is normalized, monotone, and
submodular.
\end{lemma}

Finally, the original quota constraint is equivalent to
$$
U(S)\geq Q
\quad\Longleftrightarrow\quad
Z(S)=Q.
$$
Therefore, QbEC can be formulated as
$$
\min_{S\subseteq E}
\left\{
    \sum_{e\in S}c_e
    \;\middle|\;
    Z(S)=Q
\right\},
$$
\section{Greedy Algorithm}
\label{sec:greedy}

Since the truncated utility function $Z(S)=\min\{U(S),Q\}$ is
normalized, monotone, and submodular, QbEC is an instance of
linear-cost submodular cover. We therefore apply the standard
greedy algorithm analyzed by Wolsey~\cite{wolsey1982analysis}.

Starting from $S=\emptyset$, the algorithm repeatedly selects an
edge with the minimum cost per unit of marginal truncated utility.
For an unselected edge $e=\{u,v\}$, recall that
$$
\Delta_e U(S)
=
\frac{b_u}{f_u}\mathbf{1}\{d_S(u)<f_u\}
+
\frac{b_v}{f_v}\mathbf{1}\{d_S(v)<f_v\}.
$$
While $U(S)<Q$, its truncated marginal gain is
$$
\Delta_e Z(S)
=
\min\{\Delta_e U(S),Q-U(S)\}.
$$
Thus, the next edge is chosen according to
$$
e^*
\in
\operatorname*{arg\,min}_{
    e\in E\setminus S:\,\Delta_e Z(S)>0
}
\frac{c_e}{\Delta_e Z(S)}.
$$

The truncation ensures that an edge receives credit only for
utility still needed to meet the quota. The algorithm terminates
as soon as $Z(S)=Q$, equivalently, $U(S)\geq Q$.

Algorithm~\ref{alg:qbec-greedy} maintains the selected degree $d_v$
of each vertex and the current truncated utility $z=Z(S)$.
The quantities $a_v=b_v/f_v$ are the atomic vertex benefits.
At each iteration, the algorithm scans all unselected edges and
computes their marginal gains from the degrees of their endpoints
and the remaining quota $Q-z$.

\begin{algorithm}[t]
\caption{Greedy algorithm for Quota-Benefit $f$-Edge Cover}
\label{alg:qbec-greedy}
\begin{algorithmic}[1]
\Require Graph $G=(V,E)$, costs $c_e>0$, benefits $b_v>0$,
         requirements $1\leq f_v\leq\deg_G(v)$,
         and quota fraction $\alpha\in(0,1]$
\Ensure An edge set $S\subseteq E$ with
        $U(S)\geq\alpha\sum_{v\in V}b_v$

\State $Q\gets\alpha\sum_{v\in V}b_v$
\State $S\gets\emptyset$, $z\gets 0$
\ForAll{$v\in V$}
    \State $d_v\gets 0$, $a_v\gets b_v/f_v$
\EndFor

\While{$z<Q$}
    \ForAll{$e=\{u,v\}\in E\setminus S$}
        \State $h_e\gets
            a_u\mathbf{1}\{d_u<f_u\}
            +a_v\mathbf{1}\{d_v<f_v\}$
        \State $g_e\gets\min\{h_e,Q-z\}$
    \EndFor
    \State $e^*=\{u,v\}\gets
        \operatorname*{arg\,min}_{
            e\in E\setminus S:\,g_e>0
        } c_e/g_e$
    \State $S\gets S\cup\{e^*\}$
    \State $d_u\gets d_u+1$, $d_v\gets d_v+1$
    \State $z\gets z+g_{e^*}$
\EndWhile

\State \Return $S$
\end{algorithmic}
\end{algorithm}

The algorithm is well-defined whenever the quota has not been
reached. Indeed, if $U(S)<Q\leq U(E)$, then some vertex has
$d_S(v)<f_v$. Since $\deg_G(v)\geq f_v$, that vertex has an
unselected incident edge with positive marginal utility.
Consequently, an eligible edge exists at every iteration.
Each iteration selects a new edge, so the algorithm terminates
with a feasible solution after at most $|E|$ iterations.

\subsection{Approximation Guarantee}
\label{sec:approximation}

Recall that $a_v=b_v/f_v$ is the benefit contributed by each of
the first $f_v$ selected edges incident on vertex $v$. Define
$$
a_{\min}:=\min_{v\in V}a_v,
\ \ 
a_{\max}:=\max_{v\in V}a_v,
\ \ 
D:=\max_{\{u,v\}\in E}(a_u+a_v).
$$

\begin{theorem}
\label{thm:qbec-greedy}
Let $C$ be the edge set returned by
Algorithm~\ref{alg:qbec-greedy}, and let $O$ be an optimal solution.
Then
$$
c(C)
\leq
\left(2+\ln\frac{D}{a_{\min}}\right)c(O)
\leq
\left(2+\ln\frac{2a_{\max}}{a_{\min}}\right)c(O).
$$
The guarantee holds for arbitrary positive real vertex benefits
and edge costs.
\end{theorem}

\begin{proof}
Suppose the algorithm selects edges $e_1,\ldots,e_k$. Let
$C_0=\emptyset$ and $C_i=C_{i-1}\cup\{e_i\}$, so that $C=C_k$.
Recall that for every edge $e$, the marginal of $Z$ is defined as,
$$
\Delta_e Z(S):=Z(S\cup\{e\})-Z(S)
$$

Let
$$
g_i:=Q-Z(C_i)
$$
be the residual quota after iteration $i$, and define the greedy
\emph{price per unit of utility} as
$$
\mu_i:=
\frac{c_{e_i}}{\Delta_{e_i}Z(C_{i-1})},
\qquad
\mu_0:=0.
$$
Since $Z$ is submodular, the marginal of every remaining edge can
only decrease as the selected set grows. Therefore, the minimum
cost per unit of positive marginal utility cannot decrease:
$$
0=\mu_0\leq\mu_1\leq\cdots\leq\mu_k.
$$

\paragraph{Charging the greedy cost to the optimal solution.}
Since $g_k=0$, summation by parts gives
\begin{align}
c(C_k)
&=
\sum_{i=1}^k
\mu_i(g_{i-1}-g_i) \nonumber\\
&=
\sum_{i=1}^k
(\mu_i-\mu_{i-1})g_{i-1}.
\label{eq:greedy-cost-telescoping}
\end{align}
The optimal solution satisfies $Z(O)=Q$, and hence
$Z(C_{i-1}\cup O)=Q$. By submodularity,
\begin{align}
g_{i-1}
&=
Z(C_{i-1}\cup O)-Z(C_{i-1}) \nonumber\\
&\leq
\sum_{e\in O}\Delta_e Z(C_{i-1}).
\label{eq:optimal-residual-bound}
\end{align}
Because $\mu_i-\mu_{i-1}\geq0$, substituting
Equation~\eqref{eq:optimal-residual-bound} into
Equation~\eqref{eq:greedy-cost-telescoping} yields
$$
c(C_k)
\leq
\sum_{e\in O}
\sum_{i=1}^k
(\mu_i-\mu_{i-1})\Delta_e Z(C_{i-1}).
$$
Furthermore, $Z(C_k)=Q$ implies $\Delta_e Z(C_k)=0$ for every
edge $e$. Applying summation by parts once more and using $\mu_0=0$
gives
\begin{align}
c(C_k)
&\leq \sum_{e\in O}T_e,
\label{eq:total-edge-charge}\\
T_e
&:=
\sum_{i=1}^k
\mu_i
\bigl(
\Delta_e Z(C_{i-1})-\Delta_e Z(C_i)
\bigr).
\label{eq:individual-edge-charge}
\end{align}

\paragraph{Bounding the charge to one optimal edge.}
Fix $e\in O$ and write
$$
q_i:=\Delta_e Z(C_i),
\qquad i=0,\ldots,k.
$$
By submodularity,
$$
q_0\geq q_1\geq\cdots\geq q_k=0.
$$
Whenever $q_{i-1}>0$, edge $e$ is not selected and thus available at
iteration $i$. The greedy choice therefore implies
$$
\mu_i\leq\frac{c_e}{q_{i-1}}.
$$
If $q_{i-1}=0$, then $q_i=0$ as well, so that iteration contributes
nothing to $T_e$. Consequently,
$$
T_e
\leq
c_e
\sum_{i:q_{i-1}>0}
\frac{q_{i-1}-q_i}{q_{i-1}}.
$$

For any edge $e^\prime = \{u,v\}$ and edge set $S$, its
untruncated marginal is
$$
\Delta_{e^\prime} U(S)
=
a_u\mathbf{1}\{d_S(u)<f_u\}
+
a_v\mathbf{1}\{d_S(v)<f_v\}.
$$
Thus, every positive untruncated marginal is at least $a_{\min}$.
For the fixed edge $e=\{u,v\}$, we have $\Delta_e U(\emptyset)=a_u+a_v$.
Hence,
$$
q_0
\leq \Delta_e U(\emptyset)
\leq \max_{\{x,y\}\in E}(a_x+a_y)
= D.
$$

We next show that a positive truncated marginal below $a_{\min}$
can occur only immediately before the final iteration.
Suppose
$$
0<q_i<a_{\min}.
$$
Since $\Delta_e U(C_i)\geq a_{\min}$, truncation must be active,
and therefore
$$
q_i=Q-U(C_i)=g_i.
$$
Every edge with positive untruncated marginal at $C_i$ contributes
at least $a_{\min}>g_i$. Hence, any such edge fills the remaining
quota. The next greedy iteration terminates the algorithm, so
$i=k-1$.

To bound the sum of normalized marginal decreases, we may use the
inequality
$$
\frac{x-y}{x}
\leq
\int_y^x\frac{1}{t}\,dt
=
\ln\frac{x}{y},
\qquad x\geq y>0.
$$
The transitions with $q_i\geq a_{\min}$ form an initial segment
of the nonincreasing sequence. Applying this inequality and
telescoping gives
$$
\sum_{i:q_i\geq a_{\min}}
\frac{q_{i-1}-q_i}{q_{i-1}}
\leq
\ln\frac{D}{a_{\min}},
$$
where the sum is zero if this segment is empty.

There is at most one transition from
$q_{i-1}\geq a_{\min}$ to $q_i<a_{\min}$, including a possible
transition directly to zero. Its contribution is at most one,
because
$$
0\leq
\frac{q_{i-1}-q_i}{q_{i-1}}
\leq1.
$$
If a positive value below $a_{\min}$ occurs, the preceding
argument shows that the next transition is the final transition
to zero. This contributes exactly one. These cases exhaust all
transitions with $q_{i-1}>0$, including the case $q_0<a_{\min}$.
Therefore,
$$
\sum_{i:q_{i-1}>0}
\frac{q_{i-1}-q_i}{q_{i-1}}
\leq
2+\ln\frac{D}{a_{\min}}.
$$
It follows that
$$
T_e
\leq
c_e\left(2+\ln\frac{D}{a_{\min}}\right).
$$

\paragraph{Summing the charges.}
Applying this bound to every edge of $O$ in
Equation~\eqref{eq:total-edge-charge} gives
\begin{align}
c(C_k)
&\leq
\sum_{e\in O}
c_e\left(2+\ln\frac{D}{a_{\min}}\right) \nonumber\\
&=
\left(2+\ln\frac{D}{a_{\min}}\right)c(O).
\end{align}
Finally, $D\leq2a_{\max}$ proves the second inequality.
\end{proof}

The example on a matching in Appendix~\ref{sec:qbec-greedy-lower}
shows that the logarithmic bound is tight up to constant factors.

\begin{remark}[Comparison with Wolsey's guarantees]
\label{remark:Wolsey}
Wolsey~\cite{wolsey1982analysis} provide four bounds for the greedy algorithm that depend on either the largest decrease of an
element's marginal gain, the ratio of the final and initial greedy
densities, the residual immediately before termination, or, for
integer-valued functions, the largest singleton gain. These quantities
can depend on the greedy trajectory and may become arbitrarily small
or large. In contrast, our bound
$$
2+\ln\left(\frac{D}{a_{\min}}\right),
\qquad
D:=\max_{\{u,v\}\in E}(a_u+a_v),
\quad
a_v:=\frac{b_v}{f_v},
$$
uses only input parameters and applies to real-valued benefits. It
follows by specializing Wolsey's charging argument to the rank-two
graph structure; however, it may not be uniformly stronger than Wolsey's four
general bounds. In particular, for $b_v=f_v=1$, Wolsey's integer-valued
bound gives $H(2)=3/2$, which we recover (for an integer quota) as shown next.
\end{remark}

If $b_v$ and $f_v$ are both 1 for all $v \in V$ and the quota is also an integer, the approximation guarantee of the greedy algorithm is a constant $3/2$, as shown in the following corollary and proved in the Appendix~\ref{sec:unit-benefit-cover-proof}. 
\begin{corollary}[Unit benefits and unit requirements]
\label{cor:unit-benefit-cover}
Suppose $b_v=f_v=1$ for every $v\in V$. Let
$K=\lceil\alpha|V|\rceil$. The greedy algorithm using the
truncated utility $Z(S)=\min\{U(S),K\}$ is a
$3/2$-approximation for Quota-Benefit $f$-Edge Cover.
\end{corollary}
The proof of the corollary is provided in Appendix~\ref{sec:unit-benefit-cover-proof}.

\subsection{Runtime of the Greedy Algorithm}
\label{sec:greedy-runtime}

Let $n=|V|$, $m=|E|$, and let $k$ be the number of edges selected
by the greedy algorithm. We analyze the runtime under unit-cost
arithmetic.

The algorithm maintains the selected degrees $d_S(v)$ and the
current truncated utility $Z(S)$. For an unselected edge
$e=\{u,v\}$, its marginal gain is
\[
\begin{aligned}
\Delta_e Z(S)=\min\bigl\{
& a_u\mathbf{1}\{d_S(u)<f_u\}\\
& {}+a_v\mathbf{1}\{d_S(v)<f_v\},\;Q-Z(S)\bigr\},
\end{aligned}
\]
where $a_v=b_v/f_v$. Therefore, evaluating the marginal gain and
the cost-to-gain ratio of an edge takes $O(1)$ time. Updating the
degrees and truncated utility after selecting an edge also takes
$O(1)$ time.

At each iteration, Algorithm~\ref{alg:qbec-greedy} scans the
unselected edges to find the minimum ratio. Consequently, its
total runtime is
$
O(n+km),
$
and its space requirement is $O(n+m)$. 

\subsection{Lazy Greedy implementation}
\label{sec:lazy-greedy}

Submodularity allows us to implement the same greedy selection
rule using lazy evaluation~\cite{minoux1978accelerated}. Instead of recomputing every marginal
at each iteration, we maintain previously computed cost-to-gain
ratios in a min-heap.

Suppose the ratio for an unselected edge $e$ was last evaluated
at an earlier edge set $A\subseteq S$. By submodularity,
$
\Delta_e Z(A)\geq\Delta_e Z(S).
$
Consequently, whenever the current marginal is positive we have,
$
\frac{c_e}{\Delta_e Z(A)}
\leq
\frac{c_e}{\Delta_e Z(S)}.
$
Thus, a cached ratio is a lower bound on the current ratio.
We interpret the ratio of an edge with zero marginal gain as
$+\infty$.

At each step, lazy greedy extracts the edge with the smallest
cached ratio and recomputes its marginal. If the marginal is
zero, the edge is discarded: submodularity guarantees that it
will never have positive marginal gain again. Otherwise, if
its recomputed ratio is no larger than every remaining cached
ratio, the edge is selected. If this condition does not hold,
the edge is reinserted with its updated ratio. A detailed pseudocode is provided in~\Cref{alg:qbec-lazy} in Appendix~\Cref{sec:pseudocodes}.

To reproduce the same tie-breaking rule as the full-scan
greedy algorithm, we assign each edge a fixed identifier $\operatorname{id}(e)$
and order heap keys lexicographically as
$
\lambda_e=
\left(
\frac{c_e}{\text{cached marginal of }e},
\operatorname{id}(e)
\right).
$

\paragraph{Correctness.}
Every stored key is a lower bound on its edge's current key.
When an extracted edge has a recomputed key no larger than the
minimum remaining stored key, it also has a key no larger than
the true current key of any remaining edge. It is therefore
exactly the edge selected by the full-scan greedy rule.
Discarding zero-gain edges is safe by submodularity.
With the same fixed tie-breaking order, the two implementations
select the same sequence of edges. Hence, lazy greedy inherits
the approximation guarantee of Theorem~\ref{thm:qbec-greedy}.

\paragraph{Runtime.}
The runtime of lazy greedy depends on the initial heap construction and the number of heap extractions during the algorithm's execution. The initial heap can be constructed in $O(m)$. Let $L$ denote the total number of heap extractions, including
those followed by selection, reinsertion, or permanent removal.
Each extraction requires an $O(1)$ marginal evaluation and
$O(\log m)$ heap work, including a possible reinsertion.
Therefore, the runtime is
$
O(n+m+L\log m),
$
with $O(n+m)$ space. As discussed in Appendix~\ref{sec:lazy-greedy-runtime}, $L$ could be $O(mk)$, so the theoretical runtime of lazy greedy is $O(n+m+mk\log m)$, which does not guarantee a better worst-case runtime than the standard greedy algorithm; however, empirically it is orders of magnitude faster than the standard greedy, as discussed in~\Cref{sec:experiments}.

If we set $Q = \sum_vb_v$, that is we are working on full-quota case, the runtime of lazy greedy can be improved to $O(n+m\log m)$, as shown in Appendix~\ref{sec:lazy-greedy-runtime}. \looseness=-1

%% file: experiments.tex
\section{Experiments and Results.}
\label{sec:experiments}

In this section, we evaluate QbEC on graph benchmarks. We first compare the solution cost and running time
of the standard greedy (\grdy{}), lazy version of the greedy (\lgrdy{}) and the MILP formulation implemented in Gurobi (\gurobi{}). We then compare with Parekh's LP rounding (\gpec{}) on degree-one instances and test the \lgrdy{} algorithm on large graphs.

\subsection{Datasets and implementation.}
\label{sec:experiment-setup}
\paragraph{Graphs.}
Our \texttt{SMALL} benchmark consists of five undirected graph instances from
SuiteSparse~\cite{davis2011collection} as used in ~\cite{ferdous2024semistreamingalgorithmsweightedkdisjoint, hanauerfastandheavy, khanadaptiveanonbedgecover}. They range from $\approx 100\text{K}-800\text{K}$
edges. We remove loops, merge duplicate undirected pairs, and exclude
isolated vertices. If the graphs have supplied weights, we use them; otherwise, we default to integer edge weights chosen uniformly in $[1, 100]$.

The \texttt{LARGE} benchmark has three SNAP networks, LiveJournal, Orkut and
Friendster~\cite{snapnets}, and two DIMACS10 graphs from
SuiteSparse~\cite{davis2011collection}. Their sizes range from $\approx 35M-1.8B$ edges. Detailed
sizes and graph sources appear in Appendix~\ref{app:benchmark-details}.

\paragraph{Machines and software.}
All optimization experiments use research cluster nodes at UNC Charlotte with Intel Xeon Gold 6248R processors running at a nominal frequency of 3.00 GHz. Each core has separate 32 KiB instruction and data L1 caches and a 1 MiB L2 cache. Each processor socket has 35.75 MiB of shared L3 cache, and the memory page size is 4 KiB. Small-graph jobs reserve four physical cores on the same NUMA node and 128 GiB of memory. \grdy{}, \lgrdy{}, and \gpec{} use one core, while \gurobi{} may use all four assigned cores. We reserve up to 512GB of memory for \texttt{LARGE} graphs. \looseness=-1

\subsection{Experimentation on small graphs}
\label{sec:optimization}
At vertex $v$, let $d_G(v)$ be its degree in the input graph. We run the experiment with different benefit functions, namely $b_v=d_G(v)$, $b_v=1+\max_{i} d_G(i) - d_G(v)$ and $b_v=1/d_G(v)$. In this section, we report only $b_v=1/d_G(v)$; the rest are available in Appendix~\ref{app:uniform-benefit-study}. For the benefit fraction, we set $\alpha =0.75$. Intuitively, with $b_v=1/d_G(v)$, covering a vertex with few available neighbors receives more benefit. 

\input{tables/uniform_inverse_results}
We run the experiments with $f_v = \min\{F, d_G(v)\}$, here $F\in \{1, 5, 10\}$. Due to space requirements, we only report $F=10$ here and report the rest in Appendix~\ref{app:uniform-requirements}. 
Recall that \grdy{} scans the remaining edges after each selection, whereas \lgrdy{} uses the same marginal scores and tie rule, but reuses upper bounds
on scores as described in Section~\ref{sec:lazy-greedy}. We formulate the MILP that \gurobi{} solves in \eqref{eq:qbec_milp}. Its binary variables select the edges, and its continuous variables record the selected degree at each vertex. We solve the MILP with \gurobi{} without supplying a MIP start (e.g., the greedy solution). \looseness=-1

We exclude graph loading time from all reported small-graph runtimes.
Table~\ref{tab:inverse-f10} reports the selected cost in thousands
and running time. All the methods use 5 runs per instance. For \gurobi{}, we take the best feasible cost it can find within the provided time limit, which is $4000$ seconds. The excess measures the percentage
above the optimum, or is bounded using \gurobi{}'s lower bound when
optimality is not reached. \grdy{} and \lgrdy{} both provide the exact same cost, so we report only one of them. \looseness=-1

\begin{figure*}[htb!]
    \centering
    \includegraphics[width=0.9\textwidth]{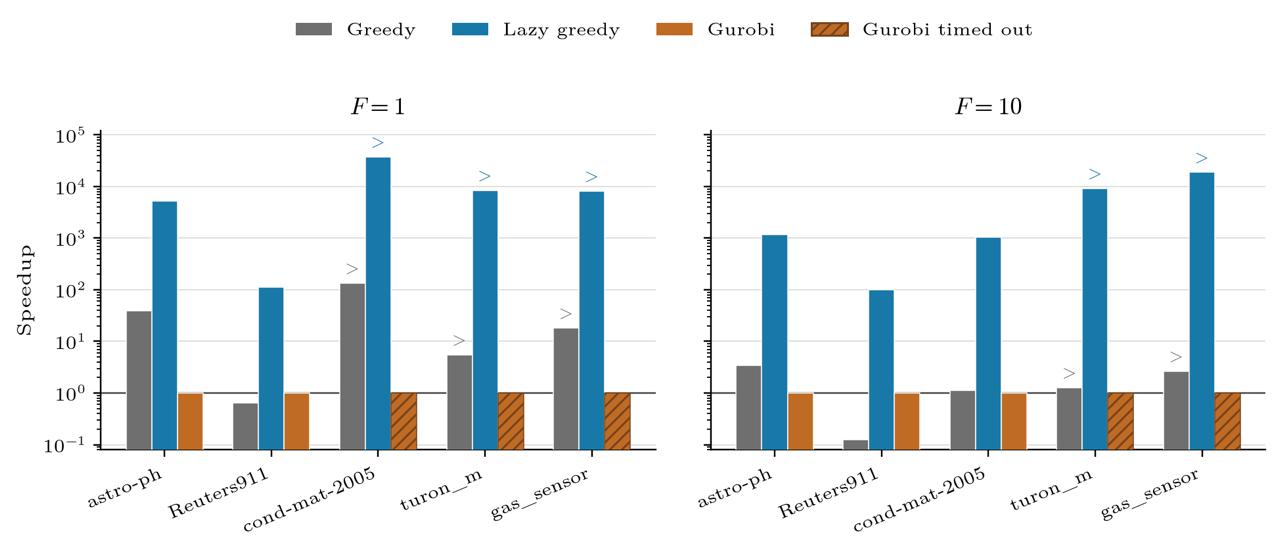}
    \caption{Running-time speedup relative to \gurobi{} for requirement caps $F=1$ and $F=10$ and $b_v=1/d_G(v)$. \gurobi{} has speedup $1$. Hatched bars indicate that \gurobi{} reached the $4{,}000$-second time limit. The $>$ sign indicates that the speedup is at least this much.}
    \label{fig:gurobi-speedup}
\end{figure*}

The results show that \lgrdy{} produces low-cost
solutions in less than half a second on every graph. On the four instances
where \gurobi{} returned a feasible solution, the cost of \lgrdy{} was
within $0.05\%$ of the best \gurobi{} cost. On \texttt{turon\_m},
\gurobi{} did not return a solution before the time limit. Despite the
small differences in cost, \lgrdy{} was between $99\times$ and more than
$18{,}911\times$ faster than \gurobi{}. It was also between $336\times$
and $7{,}237\times$ faster than \grdy{}. The \grdy{} method
finished all five instances, but it was slower because it scans every
candidate edge after each selection. Figure~\ref{fig:gurobi-speedup}
compares both greedy implementations with \gurobi{}. A greater-than sign
marks a lower bound on speedup because \gurobi{} reached the
$4{,}000$-second time limit.

The Table~\ref{tab:uniform-other-benefits} in Appendix~\ref{app:uniform-benefit-study} shows the results for the other two benefit functions for $F=5$. For the degree-benefit function ($b_v = d_G(v)$), the excess for \lgrdy{} is at most $7.4\%$, while for the reversed function ($b_v=1+\max_{u\in V}d_G(u)-d_G(v)$), it is within $2.71\%$. Similar to the inverse-degree function, \lgrdy{} is consistently orders of magnitude faster.

\subsection{Comparison with Parekh LP rounding (\gpec{}).}
\label{sec:gpec}
Setting $F=1$, one selected incident edge earns a vertex its full benefit. This reduces QbEC to a generalized partial edge cover (GPEC)~\cite{parekh2008partial}. We compare \grdy{}, \lgrdy{}, \gpec{} via Parekh's LP Rounding approach and \gurobi{} on the same five graphs with $F=1$ and $b_v = 1/d_G(v)$. \looseness=-1

The LP uses $x_e\in[0,1]$ for a fractional edge choice and
$z_v\in[0,1]$ for the uncovered fraction of vertex $v$. For required
benefit $Q$, it is
\begin{align*}
\min\quad &\sum_{e\in E}c_e x_e\\
\text{subject to}\quad
&\sum_{e\in\delta(v)}x_e+z_v\ge1 &&\forall v\in V,\\
&\sum_{v\in V}b_vz_v\le\sum_{v\in V}b_v-Q,\\
&0\le x_e,z_v\le1.
\end{align*}
Here $\delta(v)$ is the set of edges incident to $v$. The first constraint
covers each vertex through edges or its uncovered allowance. The second
limits total uncovered benefit. The optimal LP value $L$ is a lower bound on the minimum cost of an edge set.

We solve the LP relaxation using \gurobi{} dual simplex method to obtain an optimal basic feasible solution.
Parekh describes the rounding steps through a constructive
proof based on the structure of the fractional components.
Our implementation uses dynamic programming on the components, and is detailed in Appendix~\ref{app:rounding}. Parekh's bound is
\[
 c(S)\le\tfrac43L+C,\qquad
 C=\max_v\min_{e\in\delta(v)}c_e.
\]
The constant $C$ is the largest cheapest-incident-edge cost. This $C$ could be unbounded if all edge costs are very high, but in practice we do not observe this.

\input{tables/uniform_gpec_results}

Table~\ref{tab:inverse-f1} reports the selected cost and running
time for all four methods. \grdy{} and \lgrdy{} select the same edges,
so they have the same solution cost; we report their running times
separately. The \gpec{} time includes model construction, LP optimization,
and rounding. The rounding step, which utilizes standard dynamic programming, itself is linear once a basic feasible LP
solution is available.

The cost returned by \lgrdy{} is within $3.4\%$ of the lowest cost found
by any method on every graph. It produces a lower-cost solution than
\gpec{} on \texttt{astro-ph}, \texttt{Reuters911}, and \texttt{cond-mat-2005}. In comparison to \lgrdy{}, on turon\_m and
gas\_sensor, \gpec{} improves the cost by $2.7\%$ and $3.3\%$,
respectively. \lgrdy{} is the fastest method on every instance, finishing
in $0.042$--$0.488$ seconds. It is between $19\times$ and $792\times$
faster than \gpec{}. Gurobi reaches the time limit on \texttt{cond-mat-2005} and
does not return a solution on \texttt{turon\_m} or \texttt{gas\_sensor} for these settings.

\subsection{Experimentation on large graphs.}
\label{sec:large-graphs}
For the \texttt{LARGE} graphs, unless they already have usable weights, we uniformly assign weights in $[1, 1000]$. We follow the same cleaning rule as in the \texttt{SMALL} experiments and run them on the same system specification mentioned previously. We test only the \lgrdy{} algorithm here to show it can scale to much larger graphs without taking much time for the algorithm (the graph loading time is excluded). We do not report the \gurobi{} exact solver or \gpec{} with Parekh's LP rounding at this scale because they time out at the limit of $4000$ seconds. 

\input{tables/orion_scaling}

From Table~\ref{tab:orion-scaling}, we observe that \lgrdy{} takes under $500$s for Friendster, which has $1.8$ billion edges. On Kronecker, whose size is $91$ million edges, it takes only $6.34$s to complete. This empirically shows that lazy greedy can scale to large instances.



%% file: tables/uniform_inverse_results.tex
\begin{table*}[t]
\centering
\scriptsize
\setlength{\tabcolsep}{2pt}
\caption{Cost and running time for $F=10$ and $b_v=1/d_G(v)$. \textbf{Bold} costs mark the lowest observed feasible cost, and bold times mark the fastest method. A dagger marks the best \gurobi{} solution
returned within the time limit. A double dagger indicates that no
solution was returned before the process guard ended the run.
TL denotes the 4,000-second limit. Here LG=\lgrdy{} and G=\grdy{}}
\label{tab:inverse-f10}
\begin{tabular*}{\textwidth}{@{\extracolsep{\fill}}lrrrrrrrr@{}}
\toprule
& \multicolumn{3}{c}{Cost (thousands)}
& \multicolumn{3}{c}{Time (s)}
& \multicolumn{2}{c}{Speedup}\\
\cmidrule(lr){2-4}
\cmidrule(lr){5-7}
\cmidrule(l){8-9}
Graph
& LG & \gurobi{} & Excess (\%)
& G & LG & \gurobi{}
& G/LG
& \gurobi{}/LG\\
\midrule
astro-ph
& 4.857 & \textbf{4.857} & $<0.001$
& 8.601 & \textbf{0.0256} & 29.710
& $336\times$ & $1{,}159\times$\\

Reuters911
& \textbf{12.338} & \textbf{12.338} & 0
& 15.007 & \textbf{0.0187} & 1.857
& $804\times$ & $99\times$\\

cond-mat-2005
& 14.983 & \textbf{14.983} & $<0.001$
& 49.621 & \textbf{0.0541} & 56.044
& $918\times$ & $1{,}037\times$\\

turon\_m
& 17,911.673 & --$^\ddagger$ & --
& 3,130.382 & \textbf{0.433} & 4,000 (TL)
& $7{,}237\times$ & $>9{,}247\times$\\

gas\_sensor
& 4,263.912 & \textbf{4,261.889}$^\dagger$ & $\leq 0.048$
& 1,507.174 & \textbf{0.212} & 4,000 (TL)
& $7{,}125\times$ & $>18{,}911\times$\\
\bottomrule
\end{tabular*}

\end{table*}

%% file: tables/uniform_gpec_results.tex
\begin{table*}[t]
\centering
\scriptsize
\setlength{\tabcolsep}{2pt}
\caption{Cost and running time for $F=1$ and
$b_v=1/d_G(v)$. Bold marks the lowest observed feasible cost and
the fastest running time. LG and G denote lazy and ordinary greedy.
GPEC excess is measured relative to the Gurobi optimum, or its lower
bound when optimality is not proved. A dagger marks a Gurobi solution
returned at the time limit. A double dagger means that no solution was
returned. TL denotes the 4,000-second limit.}
\label{tab:inverse-f1}
\begin{tabular*}{\textwidth}
{@{\extracolsep{\fill}}lrrrrrrrrr@{}}
\toprule
& \multicolumn{4}{c}{Cost (thousands)}
& \multicolumn{4}{c}{Time (s)}
& \multicolumn{1}{c}{Speedup}\\
\cmidrule(lr){2-5}
\cmidrule(lr){6-9}
\cmidrule(l){10-10}
Graph
& LG & \gpec{} & \gurobi{} & \gpec{} excess (\%)
& G & LG & \gpec{} & \gurobi{}
& \gurobi{}/LG\\
\midrule
astro-ph
& 2.064 & 2.068 & \textbf{2.039} & 1.435
& 6.369 & \textbf{0.0475} & 0.896 & 250.17
& $5{,}271\times$\\

Reuters911
& 4.565 & 4.575 & \textbf{4.559} & 0.351
& 7.243 & \textbf{0.0423} & 2.353 & 4.732
& $112\times$\\

cond-mat-2005
& 5.982 & 6.027 & \textbf{5.925}$^\dagger$
& $\leq 1.723$
& 29.643 & \textbf{0.1058} & 2.276 & 4,000 (TL)
& $>37{,}790\times$\\

turon\_m
& 734.764 & \textbf{715.220} & --$^\ddagger$ & --
& 724.451 & \textbf{0.473} & 374.873 & 4,000 (TL)
& $>8{,}450\times$\\

gas\_sensor
& 99.910 & \textbf{96.679} & --$^\ddagger$ & --
& 220.031 & \textbf{0.488} & 106.234 & 4,000 (TL)
& $>8{,}190\times$\\
\bottomrule
\end{tabular*}
\end{table*}

%% file: tables/orion_scaling.tex
\begin{table*}[t]
\centering
\small
\setlength{\tabcolsep}{4pt}
\caption{\lgrdy{} on large graphs with $F=5$, $b_v=1/d_G(v)$,
and $\alpha=0.75$. Card. represent the size of the solution as a percentage of the total number of edges. Peak denotes the peak resident memory in GiB.}
\label{tab:orion-scaling}
\begin{tabular*}{\textwidth}{@{\extracolsep{\fill}}llrrrrr@{}}
\toprule
Graph & Edge costs & Card. (\%) & Cost
      & \lgrdy{} (s) & Peak (GiB)\\
\midrule
LiveJournal
  & Uniform & 7.25 & 612,921,434.65
  & 12.38  & 1.12\\
Kronecker
  & Supplied & 0.65 & 588,496.00
  & 6.34 &  2.74\\
Orkut
  & Uniform & 4.16 & 375,868,584.21
  & 67.54 &  3.60\\
Random geometric
  & Uniform & 24.00 & 4,328,073,462.47
  & 117.26 &  4.42\\
Friendster
  & Uniform & 1.75 & 8,175,085,638.82
  & 439.28 &  54.94\\
\bottomrule
\end{tabular*}
\end{table*}

%% file: classification.tex
\section{Application to Graph Construction}
\label{sec:classification}
We now ask whether QbEC can construct sparse graphs that support accurate
prediction for ML downstream tasks. Each graph is built from vertex features alone. When a dataset
supplies network edges, we discard them before construction. We compare QbEC
with $k$-nearest-neighbor ($k$NN)~\cite{van2020survey}, mutual $k$NN~\cite{Ozaki+CoNLL11}, and random graphs at
similar edge counts. A Multilayer Perceptron (MLP) provides a reference that uses features without
passing messages along a graph.

\begin{figure*}[t]
\centering
\includegraphics[width=\textwidth]{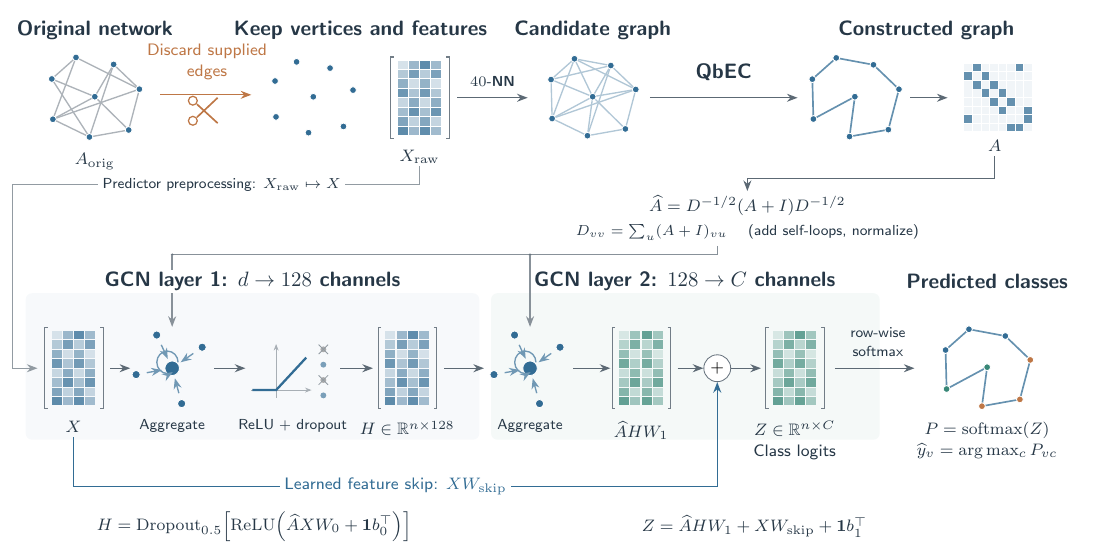}
\caption{Feature-based QbEC construction and the residual GCN used for
classification. Original graph edges are removed before construction. Here $n$ is the number of vertices, $d$ is the feature dimension, and $C$ is the number of classes.}
\label{fig:classification-pipeline}
\end{figure*}

Figure~\ref{fig:classification-pipeline} shows an overview of the experiment. All
vertex features are available during graph construction, including features
for test vertices, but no labels are used. The resulting graph is fixed
before training. This is a transductive setting: test features are visible,
while test labels remain hidden. In the figure, $n$ is the number of
vertices, $d$ is the feature dimension, and $C$ is the number of classes.

\subsection{Graph construction}
\label{sec:features}

Every construction method starts from the same candidate pool. For each
vertex, we find its 40 nearest neighbors in feature space and take the
undirected union of those choices. If this graph is disconnected, we add
minimum spanning tree edge candidates as described in
Appendix~\ref{app:class-preprocessing}. Let $z_v$ be the feature vector used
for neighbor search and let $d_{uv}=\lVert z_u-z_v\rVert_2^2$. Candidate
edge $uv$ has cost
\begin{equation}
 c_{uv}=0.05+\frac{d_{uv}}{\max\{s,10^{-12}\}},
 \label{eq:feature-cost}
\end{equation}
where $s$ is the median positive candidate distance, or one if every
distance is zero. Median scaling makes costs comparable within a dataset as done in ~\cite{garreau2018median},
and the offset keeps them positive.

Let $d_P(v)$ be the degree of $v$ in the candidate pool. We give
every nonisolated vertex the same benefit and set
 $b_v=1$, and $f_v=\min\{F,d_P(v)\}$
with $F\in\{4,8,16\}$.
The minimum with $d_P(v)$ keeps the requirement feasible when a vertex has
fewer than $F$ candidate neighbors. We use quota
fraction of $0.75$ or $1$.

We test locally scaled versions of these feature distances as in~\cite{zelnik2004self}. Let
$h_v$ be the squared distance from $v$ to its seventh candidate neighbor.
The locally scaled distance of edge $uv$ is
\[
 \widetilde d_{uv}=\frac{d_{uv}}{\sqrt{h_u h_v}}.
\]
We treat the choice between $d_{uv}$ and $\widetilde d_{uv}$ in
\eqref{eq:feature-cost} as a hyperparameter.
Appendix~\ref{app:constant-settings} lists the settings used for each dataset.

$k$NN retains an edge when either endpoint ranks the other among its
$k$ nearest neighbors. Mutual $k$NN~\cite{Ozaki+CoNLL11} requires both
endpoints to do so.
For each QbEC configuration, we consider pairs of integer $k$ values for
union and mutual $k$NN. A pair qualifies if the largest of the three
graphs has at most 5\% more edges than the smallest. If no pair qualifies,
we omit that QbEC configuration from the matched comparison. Each $k$NN
graph retains all edges produced at its chosen $k$.
The random graph has exactly the same number of edges as the QbEC graph.
The graph construction itself uses no labels or prediction scores.

\subsection{Training and evaluation}
\label{sec:classifier}
\input{tables/constant_benefit_results}
\input{tables/supervised_full_run}

We evaluate on 14 datasets: Cora, CiteSeer, and PubMed are citation
networks~\cite{yang2016planetoid}; Actor, Cornell, Texas, and Wisconsin
are taken from the Geom-GCN collection~\cite{pei2020geomgcn}; Amazon
Photo, Amazon Computers, and Coauthor CS follow the benchmark of
Shchur et al.~\cite{shchur2018pitfalls}. We use the Digits dataset
distributed with scikit-learn~\cite{pedregosa2011scikit}. Dry Bean,
PenDigits, and Landsat come from the UCI Machine Learning
Repository~\cite{kellyuci}. We prepare features and candidates in Python and run QbEC selection with the
\texttt{C++} lazy-greedy implementation. The classifier uses Python 3.12.3,
PyTorch 2.11.0, CUDA 12.8, and one NVIDIA RTX A4000
GPU with 16\,GiB of memory.

For eleven datasets, we sample twenty training labels per class from the
training pool. Cornell, Texas, and Wisconsin are too small for this rate, so we use half the training labels
in each supplied split.

Appendix~\ref{app:class-data} gives the exact counts and partition rules. 

The classifier is a two-layer residual graph convolutional network
(GCN)~\cite{kipf2017semi}. For binary adjacency $A$, its propagation matrix
is
\[
 \widehat A=D^{-1/2}(A+I)D^{-1/2},
\]
where $D$ contains the row sums of $A+I$. The identity adds self-loops, and
the degree factors normalize neighbor contributions. We also use a learned skip map that sends the input features directly to the output. For the edge weights, we use either binary adjacency or feature-based affinity weights
$w_{uv}=\exp\{-\min(\widetilde d_{uv},50)\}$, following the locally scaled
Gaussian affinity of Zelnik-Manor and Perona~\cite{zelnik2004self}.
The MLP uses the same architecture with $\widehat A=I$, which removes
communication between vertices. Figure~\ref{fig:classification-pipeline}
presents the layer equations. \looseness=-1

Every model uses 128 hidden units, dropout 0.5, and Adam with learning rate
0.01~\cite{kingma2015adam}. Weight decay is $5\times10^{-4}$. We minimize
cross-entropy on the training vertices for at most 500 epochs and stop after
50 epochs without a lower validation loss. Test accuracy is measured once
from the checkpoint with the lowest validation loss.

\subsection{Classification results}
\label{sec:classification-results}

We test with semi-supervised and supervised learning settings as shown in Table ~\ref{tab:constant-benefits} and ~\ref{tab:constant-benefit-full}. Additional  experiments across multiple graph sizes are reported in Appendix \ref{app:class-results}.

Table~\ref{tab:constant-benefits} reports mean test accuracy and sample
standard deviation. Bold marks the highest unrounded mean in each row. QbEC accuracy exceeds both matched $k$NN means on eight of the fourteen datasets. For
example, it reaches 66.77\% on Cora, compared with 64.08\% for $k$NN and
66.17\% for mutual $k$NN. On Amazon Photo, the corresponding accuracies are
81.67\%, 80.07\%, and 80.13\%. QbEC also has the highest mean on Cornell.
On Wisconsin, the graph-free MLP has the highest mean at 82.75\%, followed
by QbEC at 82.35\%. On 13 of the 14 datasets, the classifier achieved higher mean test accuracy with the QbEC graph than with the random graph.

In Table~\ref{tab:constant-benefit-full}, we show results for the supervised
setting, where the MLP is trained on the full training set. QbEC remains
competitive but loses to the MLP on PubMed, Actor, Dry Bean, Cornell, Texas,
and Wisconsin. This is in
line with what we expect, since the MLP can perform well when the features
and the larger set of training labels already contain enough information
for classification, it does not need graph structure information.

We also compare four benefit functions while holding the candidate graph,
$F$, $\alpha$, edge costs, GCN weights, label partitions, and model seeds fixed.
With semi-supervised training, the average QbEC accuracy is 76.25\% for
$b_v=1$, compared with 75.46\% for $b_v=1/d_P(v)$, 75.59\% for
$b_v=d_P(v)$, and 75.93\% for reverse-degree benefits. Constant benefits
exceed inverse-degree benefits on 10 of the 14 datasets. The complete
controlled comparison appears in Appendix~\ref{app:controlled-benefits}.



%% file: tables/constant_benefit_results.tex
\begin{table*}[!t]
\centering
\small
\setlength{\tabcolsep}{3pt}
\caption{Semi-Supervised test accuracy with constant vertex benefits ($b_v=1$). Edge counts
appear below the graph-based results. \textbf{Bold} indicates the best test accuracy for each dataset.}
\label{tab:constant-benefits}

\begin{tabular*}{\textwidth}{@{\extracolsep{\fill}}lrrrrr@{}}
\toprule
Dataset & MLP & QbEC & $k$NN & Mutual $k$NN & Random\\
\midrule

Cora
& $58.83\pm1.91$
& \shortstack{$\mathbf{66.77\pm2.12}$\\{\scriptsize 11,000 edges}}
& \shortstack{$64.08\pm1.65$\\{\scriptsize 10,483 edges}}
& \shortstack{$66.17\pm1.75$\\{\scriptsize 10,724 edges}}
& $57.47\pm0.98$\\[2pt]

CiteSeer
& $54.60\pm2.10$
& \shortstack{$64.06\pm1.49$\\{\scriptsize 13,941 edges}}
& \shortstack{$\mathbf{65.17\pm1.35}$\\{\scriptsize 14,157 edges}}
& \shortstack{$64.44\pm1.14$\\{\scriptsize 14,284 edges}}
& $59.66\pm1.40$\\[2pt]

PubMed
& $68.58\pm1.97$
& \shortstack{$70.53\pm3.26$\\{\scriptsize 40,321 edges}}
& \shortstack{$71.03\pm2.82$\\{\scriptsize 41,305 edges}}
& \shortstack{$\mathbf{71.35\pm2.61}$\\{\scriptsize 40,662 edges}}
& $69.21\pm2.17$\\[2pt]

Actor
& $26.35\pm1.24$
& \shortstack{$\mathbf{26.78\pm1.35}$\\{\scriptsize 12,027 edges}}
& \shortstack{$26.37\pm3.56$\\{\scriptsize 11,623 edges}}
& \shortstack{$26.39\pm3.42$\\{\scriptsize 11,481 edges}}
& $20.42\pm3.97$\\[2pt]

Digits
& $93.62\pm0.79$
& \shortstack{$97.04\pm0.80$\\{\scriptsize 5,391 edges}}
& \shortstack{$\mathbf{97.14\pm0.82}$\\{\scriptsize 5,474 edges}}
& \shortstack{$96.87\pm0.96$\\{\scriptsize 5,631 edges}}
& $93.00\pm0.74$\\[2pt]

Dry Bean
& $89.17\pm0.60$
& \shortstack{$\mathbf{89.42\pm0.54}$\\{\scriptsize 54,963 edges}}
& \shortstack{$89.07\pm1.50$\\{\scriptsize 54,923 edges}}
& \shortstack{$89.00\pm1.55$\\{\scriptsize 52,661 edges}}
& $89.06\pm1.57$\\[2pt]

Cornell
& $68.11\pm6.16$
& \shortstack{$\mathbf{71.35\pm4.10}$\\{\scriptsize 1,578 edges}}
& \shortstack{$69.46\pm4.94$\\{\scriptsize 1,533 edges}}
& \shortstack{$70.81\pm3.32$\\{\scriptsize 1,514 edges}}
& $67.30\pm5.62$\\[2pt]

Texas
& $74.59\pm5.60$
& \shortstack{$77.30\pm4.91$\\{\scriptsize 767 edges}}
& \shortstack{$77.30\pm6.77$\\{\scriptsize 758 edges}}
& \shortstack{$\mathbf{77.84\pm4.38}$\\{\scriptsize 786 edges}}
& $72.70\pm4.84$\\[2pt]

Wisconsin
& $\mathbf{82.75\pm3.77}$
& \shortstack{$82.35\pm5.37$\\{\scriptsize 1,039 edges}}
& \shortstack{$80.39\pm4.24$\\{\scriptsize 998 edges}}
& \shortstack{$81.18\pm4.91$\\{\scriptsize 999 edges}}
& $75.29\pm3.94$\\[2pt]

Amazon Photo
& $76.71\pm2.01$
& \shortstack{$\mathbf{81.67\pm1.20}$\\{\scriptsize 22,950 edges}}
& \shortstack{$80.07\pm2.13$\\{\scriptsize 23,852 edges}}
& \shortstack{$80.13\pm1.89$\\{\scriptsize 23,135 edges}}
& $78.64\pm0.99$\\[2pt]

Amazon Computers
& $65.79\pm1.58$
& \shortstack{$\mathbf{72.99\pm1.50}$\\{\scriptsize 63,723 edges}}
& \shortstack{$68.20\pm6.77$\\{\scriptsize 63,197 edges}}
& \shortstack{$69.95\pm3.30$\\{\scriptsize 63,019 edges}}
& $70.54\pm0.84$\\[2pt]

Coauthor CS
& $88.81\pm0.41$
& \shortstack{$91.55\pm0.24$\\{\scriptsize 78,141 edges}}
& \shortstack{$90.86\pm0.62$\\{\scriptsize 76,384 edges}}
& \shortstack{$\mathbf{91.64\pm0.41}$\\{\scriptsize 77,275 edges}}
& $89.41\pm0.27$\\[2pt]

PenDigits
& $89.59\pm1.29$
& \shortstack{$\mathbf{92.66\pm1.00}$\\{\scriptsize 44,641 edges}}
& \shortstack{$92.64\pm2.28$\\{\scriptsize 45,246 edges}}
& \shortstack{$92.51\pm2.38$\\{\scriptsize 46,047 edges}}
& $91.85\pm3.23$\\[2pt]

Landsat
& $83.05\pm0.78$
& \shortstack{$83.07\pm1.02$\\{\scriptsize 26,765 edges}}
& \shortstack{$\mathbf{84.17\pm0.18}$\\{\scriptsize 27,431 edges}}
& \shortstack{$84.03\pm0.97$\\{\scriptsize 27,219 edges}}
& $83.27\pm0.53$\\[2pt]

\bottomrule
\end{tabular*}
\end{table*}

%% file: tables/supervised_full_run.tex
\begin{table*}[htb!]
\centering
\scriptsize
\setlength{\tabcolsep}{4pt}
\caption{Supervised test accuracy (\%) using all available training labels.
\textbf{Bold} indicates the best result.}
\label{tab:constant-benefit-full}

\begin{tabular*}{\textwidth}{@{\extracolsep{\fill}}lrrrrr@{}}
\toprule
Dataset & MLP & QbEC & $k$NN & Mutual $k$NN & Random \\
\midrule

Cora
& 74.39 $\pm$ 0.30
& \textbf{76.23 $\pm$ 0.22}
& 74.04 $\pm$ 0.33
& 75.56 $\pm$ 0.21
& 66.79 $\pm$ 0.15 \\

CiteSeer
& 69.73 $\pm$ 0.19
& 70.14 $\pm$ 0.08
& 70.24 $\pm$ 0.20
& \textbf{70.69 $\pm$ 0.20}
& 65.15 $\pm$ 0.21 \\

PubMed
& \textbf{87.51 $\pm$ 0.05}
& 82.84 $\pm$ 0.11
& 82.85 $\pm$ 0.05
& 82.93 $\pm$ 0.06
& 80.07 $\pm$ 0.07 \\

Actor
& \textbf{35.69 $\pm$ 0.45}
& 35.19 $\pm$ 0.12
& 34.33 $\pm$ 0.26
& 35.61 $\pm$ 0.29
& 31.03 $\pm$ 0.41 \\

Digits
& 97.46 $\pm$ 0.31
& \textbf{98.91 $\pm$ 0.24}
& 98.78 $\pm$ 0.17
& 98.60 $\pm$ 0.23
& 95.07 $\pm$ 0.22 \\

Dry Bean
& \textbf{93.31 $\pm$ 0.13}
& 93.28 $\pm$ 0.07
& 93.23 $\pm$ 0.07
& 93.29 $\pm$ 0.07
& 92.81 $\pm$ 0.08 \\

Cornell
& \textbf{73.51 $\pm$ 4.01}
& 71.89 $\pm$ 4.10
& 71.89 $\pm$ 3.65
& 72.43 $\pm$ 3.07
& 68.38 $\pm$ 4.60 \\

Texas
& 82.16 $\pm$ 4.91
& 78.92 $\pm$ 5.86
& \textbf{83.24 $\pm$ 6.08}
& 81.62 $\pm$ 6.34
& 74.86 $\pm$ 4.78 \\

Wisconsin
& \textbf{85.88 $\pm$ 3.22}
& 83.53 $\pm$ 2.97
& 82.94 $\pm$ 3.46
& 84.51 $\pm$ 3.63
& 77.45 $\pm$ 3.73 \\

Amazon Photo
& 80.43 $\pm$ 0.14
& 80.78 $\pm$ 0.11
& \textbf{82.54 $\pm$ 0.07}
& 80.52 $\pm$ 0.07
& 80.68 $\pm$ 0.29 \\

Amazon Computers
& 67.81 $\pm$ 0.58
& 68.65 $\pm$ 0.27
& 68.43 $\pm$ 0.04
& \textbf{68.72 $\pm$ 0.10}
& 67.89 $\pm$ 0.20 \\

Coauthor CS
& 91.95 $\pm$ 0.04
& 92.52 $\pm$ 0.06
& \textbf{92.86 $\pm$ 0.01}
& 92.81 $\pm$ 0.03
& 90.28 $\pm$ 0.09 \\

PenDigits
& 96.21 $\pm$ 0.08
& \textbf{96.93 $\pm$ 0.06}
& 96.85 $\pm$ 0.19
& 96.92 $\pm$ 0.17
& 96.90 $\pm$ 0.04 \\

Landsat
& 90.03 $\pm$ 0.33
& \textbf{91.71 $\pm$ 0.16}
& 91.58 $\pm$ 0.25
& 91.37 $\pm$ 0.20
& 89.97 $\pm$ 0.23 \\

\bottomrule
\end{tabular*}
\end{table*}

%% file: conclusion.tex
\section{Conclusion.}
We introduce the Quota-Benefit $f$-edge cover (QbEC) problem that generalizes the minimum weight $f$-edge cover. We show that the benefit function is monotone and submodular, connecting QbEC to the linear-cost submodular cover problem. We analyze a natural greedy algorithm and its empirically faster variant (lazy greedy) for QbEC, implement them, and compare them against other approaches. Our results show that the lazy greedy approach is orders of magnitude faster than the greedy and the MILP-based optimal algorithm across different degree requirements ($f$) and benefit functions ($b_v$s). We also observe that the greedy approach retains a solution very close to optimal, despite not having a constant-factor guarantee. 

We also show that QbEC could be a candidate approach to construct a graph for an ML dataset. For this experiment, we treat the graph dataset as only node feature vectors and aim to construct a graph with only node features. Compared with standard and mutual $k$-NN, our approach constructs graphs that achieve better accuracy on many graphs. Our experiments show that uniform benefit is better than inverse-degree benefit for graph construction. This motivates future research to systematically study different benefit functions for this application.

%% file: appendix-proof.tex
\section{Omitted Proofs and Runtime Analysis}
\subsection{Proof of Lemma~\ref{lem:truncated_utility_submodular}}
\begin{proof}
Normalization and monotonicity follow immediately from the
normalization and monotonicity of $U$.

Consider $A\subseteq B\subseteq E$ and $e\in E\setminus B$. If
$U(B)\geq Q$, then
$$
\Delta_e Z(B)=0,
$$
and monotonicity gives $\Delta_e Z(A)\geq 0=\Delta_e Z(B)$.

Otherwise, $U(B)<Q$. Since $U$ is monotone, $U(A)\leq U(B)<Q$.
Lemma~\ref{lem:utility_submodular} gives
$$
\Delta_e U(A)\geq\Delta_e U(B),
$$
and $U(A)\leq U(B)$ gives
$$
Q-U(A)\geq Q-U(B).
$$
Therefore,
\begin{align}
\Delta_e Z(A)
&=
\min\{\Delta_e U(A),Q-U(A)\} \nonumber\\
&\geq
\min\{\Delta_e U(B),Q-U(B)\} \nonumber\\
&=
\Delta_e Z(B).
\end{align}
Hence, $Z$ is submodular.
\end{proof}

\subsection{A matching lower bound}
\label{sec:qbec-greedy-lower}

\begin{proposition}[Tightness of the logarithmic bound]
For every integer $L\geq 4$, there is a QbEC instance on a matching
with $f_v=1$ for every vertex and $\alpha=1/2$ on which greedy attains
\[
\frac{c(C)}{c(O)}
=
\frac{1}{3}\log_2\left(\frac{D}{a_{\min}}\right)
=
\frac{L}{3}.
\]
\end{proposition}

\begin{proof}
Set $Q=2^{L-1}$ and take a matching with one edge $e^\star$ and $L$
edges $h_1,\ldots,h_L$. Give $e^\star$ cost $1$ and total endpoint
benefit $Q$. Give $h_i$ total endpoint benefit $Q/2^i$ for
$1\leq i<L$, and give $h_L$ total endpoint benefit $1$. Each $h_i$
has cost $1/3$. Split each edge's benefit equally between its
endpoints and set $f_v=1$ for every vertex.

The $h_i$ have total benefit $Q$, so $B=2Q$ and $\alpha=1/2$ gives
quota $Q$. The edge $e^\star$ alone meets the quota at cost $1$.
A feasible solution using only the $h_i$ must take all $L$ of them
at cost $L/3>1$. Thus $c(O)=1$.

Because the edges are disjoint, the untruncated gain of each
unselected edge is its total endpoint benefit. At remaining quota
$r$, the truncated gain of $e^\star$ is $r$, giving a cost per unit
of gain of $1/r$. Initially $r=Q$, and the largest remaining
$h_i$ has benefit $r/2$. Its cost per unit of gain is
$2/(3r)<1/r$, so greedy selects it. Each such selection halves
$r$, and the largest remaining $h_i$ continues to have benefit
$r/2$ until $r=1$. At that point the last $h_i$ meets the remaining
quota at cost $1/3$, so greedy selects it and terminates.

Therefore $c(C)=L/3$. Since $D=Q$ and $a_{\min}=1/2$, we have
$D/a_{\min}=2^L$. This gives the stated ratio and matches the
logarithmic dependence in Theorem~\ref{thm:qbec-greedy}.
\end{proof}

\subsection{Proof of \Cref{cor:unit-benefit-cover}}
\label{sec:unit-benefit-cover-proof}
\begin{proof}
Since $b_v=f_v=1$, the utility $U(S)$ counts the vertices
incident to at least one edge in $S$. Consequently, $U(S)$
is integer-valued, and
$$
U(S)\geq\alpha|V|
\quad\Longleftrightarrow\quad
U(S)\geq K.
$$
Thus, rounding the quota to $K$ preserves the feasible
solutions and the optimal cost.

Let $C_0,\ldots,C_t$ be the greedy sequence, and let $O$
be an optimal solution. For each $e\in O$, define
$$
q_{e,i}:=Z(C_i\cup\{e\})-Z(C_i).
$$
Adding an edge covers at most two new vertices. Since
$K$ is an integer, each $q_{e,i}$ belongs to $\{0,1,2\}$.
Submodularity implies that this sequence is nonincreasing,
and termination implies $q_{e,t}=0$.

The charging argument in the preceding proof gives
$$
c(C_t)
\leq
\sum_{e\in O}c_e
\sum_{\substack{1\leq i\leq t\\q_{e,i-1}>0}}
\frac{q_{e,i-1}-q_{e,i}}{q_{e,i-1}}.
$$
Repeated marginal values contribute zero. The largest
possible inner sum occurs when the marginal decreases
from $2$ to $1$ and then to $0$, giving
$$
\sum_{\substack{1\leq i\leq t\\q_{e,i-1}>0}}
\frac{q_{e,i-1}-q_{e,i}}{q_{e,i-1}}
\leq
\frac{2-1}{2}+\frac{1-0}{1}
=\frac32.
$$
Therefore,
$$
c(C_t)\leq\frac32\sum_{e\in O}c_e
=\frac32\,c(O).
$$
\end{proof}

\subsection{Detailed runtime analysis of Lazy greedy algorithm}
\label{sec:lazy-greedy-runtime}

Let $L$ denote the total number of heap extractions, including
those followed by selection, reinsertion, or permanent removal.
Each extraction requires an $O(1)$ marginal evaluation and
$O(\log m)$ heap work, including a possible reinsertion.
Therefore, the runtime is
$
O(n+m+L\log m),
$
with $O(n+m)$ space.

Between two successive edge selections, the selected set and
all current marginals remain unchanged. An edge reinserted during
this interval has an exact current key. If it is extracted again
before another edge is selected, it passes the acceptance test.
Thus, an edge can undergo at most one unsuccessful reinsertion
between successive selections. There are at most $k$ selections
and at most $m$ permanent removals, giving $L=O(mk)$.
The resulting worst-case upper bound is
$
O(n+m+mk\log m).
$
Lazy evaluation can substantially reduce the number of marginal
evaluations, but it does not guarantee a better worst-case
runtime than the full-scan implementation.

\paragraph{The full-quota case.}
When $\alpha=1$, the quota is $Q=U(E)$, so $Z(S)=U(S)$ for every
$S\subseteq E$. For an unselected edge $e=\{u,v\}$, its marginal
can then change only when $u$ or $v$ reaches its degree
requirement. Each endpoint reaches its requirement at most once,
so the marginal of an unselected edge changes at most twice.

Every unsuccessful reinsertion requires a strict increase in
the edge's cached ratio, and therefore a decrease in its marginal
since its previous evaluation. Consequently, each edge is
reinserted at most twice. Including selections and permanent
removals, there are $O(m)$ heap extractions. The runtime becomes
$
O(n+m\log m).
$

For $\alpha<1$, this argument does not apply: the remaining quota
$Q-Z(S)$ can decrease an edge's truncated marginal even when
neither endpoint reaches its requirement. The general bound above
therefore accounts for repeated reevaluations caused by quota
truncation.

%% file: appendix-pseudocode.tex
\section{Lazy-Greedy Pseudocode}
\label{sec:pseudocodes}
\mbox{}\par\smallskip
\noindent\begin{minipage}{\columnwidth}
\refstepcounter{algorithm}
\hrule\vspace{2pt}
\textbf{Algorithm \thealgorithm}\quad Lazy greedy for QbEC
\label{alg:qbec-lazy}
\begin{algorithmic}[1]
\Require QbEC instance $(G,c,b,f,\alpha)$
\Ensure $S\subseteq E$ with $U(S)\geq Q$
\State $Q\gets\alpha\sum_{v\in V}b_v$, $S\gets\emptyset$, $z\gets0$
\State $d_v\gets0$, $a_v\gets b_v/f_v$ for all $v\in V$
\State Build min-heap $\mathcal{H}$ with key
\Statex \hspace{\algorithmicindent}
    $(c_e/\min\{a_u+a_v,Q\},\operatorname{id}(e))$ for $e=\{u,v\}\in E$
\While{$z<Q$}
    \State $e=\{u,v\}\gets\operatorname{ExtractMin}(\mathcal{H})$
    \State $g\gets\min\{a_u\ind\{d_u<f_u\}+a_v\ind\{d_v<f_v\},Q-z\}$
    \State \textbf{if} $g=0$ \textbf{then continue}
    \State $\lambda\gets(c_e/g,\operatorname{id}(e))$
    \If{$\mathcal{H}\neq\emptyset$ and $\lambda>\operatorname{MinKey}(\mathcal{H})$}
        \State Reinsert $e$ with key $\lambda$ and \textbf{continue}
    \EndIf
    \State $S\gets S\cup\{e\}$, $z\gets z+g$, $d_w\gets d_w+1$ for $w\in e$
\EndWhile
\State \Return $S$
\end{algorithmic}
\vspace{2pt}\hrule
\end{minipage}

%% file: appendix_optimization.tex
\section{Experimental Details}
\label{app:optimization}

\subsection{Benchmarks and execution protocol}
\label{app:benchmark-details}
Table~\ref{tab:optimization-graphs} lists the graphs used in
Section~\ref{sec:experiments}.

\input{tables/optimization_graphs_compact}

For each small graph, $b_v=1/d_G(v)$, $f_v=\min\{F,d_G(v)\}$, and
$\alpha=0.75$. Benefits are rounded to nine decimal places and are subsequently multiplied with $10^9$ and we take the integer part of that value. Every returned edge set is replayed to verify its
cost, uniqueness, and quota. Greedy and lazy greedy use the same score and
edge-identifier tie rule; all completed pairs select the same edge sequence.

Each completed small-graph configuration is measured five times.  Reported greedy and lazy-greedy times are
means over five runs. Gurobi times are means over five runs when it reaches optimality and the 4,000-second limit otherwise.

\subsection{Intermediate coverage requirement}
\label{app:inverse-f5}
\label{app:uniform-requirements}
The main text reports $F=10$, while the Parekh comparison uses $F=1$.
Table~\ref{tab:inverse-f5} supplies the intermediate setting $F=5$ under the
same benefits, costs, and quota. Lazy greedy remains within 0.31\% of the
best Gurobi cost returned on every comparable graph and finishes in less
than one second throughout.

\input{tables/inverse_f5}

\subsection{Alternative vertex benefits}
\label{app:uniform-benefit-study}
Table~\ref{tab:uniform-other-benefits} reports the additional $b_v=d_G(v)$ and
$b_v=1 + \max_{i} d_G(i) - d_G(v)$ benefit experiments referenced in Section~\ref{sec:optimization}.
These sensitivity runs use the broader ten-graph suite and $F=5$.

\input{tables/uniform_alternative_benefits}

\input{appendix_parekh_rounding}

%% file: tables/optimization_graphs_compact.tex
\begin{table}[!tbp]
\centering
\small
\setlength{\tabcolsep}{3pt}
\caption{Graphs after removing self-loops, duplicate undirected edges, and
isolated vertices. Intervals indicate uniform cost sampling.}
\label{tab:optimization-graphs}
\begin{tabular*}{\columnwidth}{@{\extracolsep{\fill}}llrr@{}}
\toprule
Graph & Edge costs & Vertices & Edges \\
\midrule
\multicolumn{4}{@{}l}{\texttt{SMALL}} \\
astro-ph & Supplied & 16,046 & 121,251 \\
Reuters911 & Supplied & 13,314 & 148,038 \\
cond-mat-2005 & Supplied & 39,577 & 175,691 \\
turon\_m & $[1,100]$ & 189,924 & 778,531 \\
gas\_sensor & $[1,100]$ & 66,917 & 818,224 \\
\addlinespace[3pt]
\multicolumn{4}{@{}l}{\texttt{LARGE}} \\
LiveJournal & $[1,1000]$ & 3,997,962 & 34,681,189 \\
Kronecker & Supplied & 1,544,087 & 91,040,932 \\
Orkut & $[1,1000]$ & 3,072,441 & 117,185,083 \\
Random geometric & $[1,1000]$ & 16,777,215 & 132,557,200 \\
Friendster & $[1,1000]$ & 65,608,366 & 1,806,067,135 \\
\bottomrule
\end{tabular*}
\end{table}

%% file: tables/inverse_f5.tex
\begin{table*}[htb!]
\centering
\scriptsize
\setlength{\tabcolsep}{2pt}
\caption{Cost and running time for $F=5$ and $b_v=1/d_G(v)$. Bold costs mark the lowest observed feasible cost, and bold times mark the
fastest method. A dagger marks the best Gurobi solution returned within the
time limit. A double dagger indicates that no solution was returned before
the process guard ended the run. TL denotes the 4,000-second limit.}
\label{tab:inverse-f5}
\begin{tabular*}{\textwidth}{@{\extracolsep{\fill}}lrrrrrrrr@{}}
\toprule
& \multicolumn{3}{c}{Cost (thousands)}
& \multicolumn{3}{c}{Time (s)}
& \multicolumn{2}{c}{Speedup}\\
\cmidrule(lr){2-4}
\cmidrule(lr){5-7}
\cmidrule(l){8-9}
Graph
& \lgrdy{} & \gurobi{} & Excess (\%)
& \grdy{} & \lgrdy{} & \gurobi{}
& \grdy{}/\lgrdy{}
& \gurobi{}/\lgrdy{}\\
\midrule
astro-ph
& 4.570 & \textbf{4.568}$^\dagger$ & $\leq0.060$
& 12.096 & \textbf{0.0185} & 4,000 (TL)
& $654\times$ & $>216{,}000\times$\\

Reuters911
& \textbf{11.996} & \textbf{11.996} & 0
& 16.962 & \textbf{0.0271} & 2.284
& $626\times$ & $84\times$\\

cond-mat-2005
& 14.136 & \textbf{14.130} & 0.041
& 57.009 & \textbf{0.0838} & 29.890
& $680\times$ & $357\times$\\

turon\_m
& 9,705.709 & \textbf{9,676.618}$^\dagger$ & $\leq0.301$
& 2,525.183 & \textbf{0.316} & 4,000 (TL)
& $7{,}988\times$ & $>12{,}653\times$\\

gas\_sensor
& 1,187.505 & --$^\ddagger$ & --
& 785.120 & \textbf{0.308} & 4,000 (TL)
& $2{,}548\times$ & $>12{,}982\times$\\
\bottomrule
\end{tabular*}

\end{table*}

%% file: tables/uniform_alternative_benefits.tex
\begin{table*}[!htbp]
\centering\footnotesize\setlength{\tabcolsep}{2pt}
\caption{Other vertex benefits at $F=5$. A dash indicates that it has timed out. Degree means $b_v=d_G(v)$ whereas reversed means $b_v=1 + \max_{i}d_g(i) - d_G(v)$}
\label{tab:uniform-other-benefits}
\begin{tabular*}{\textwidth}{@{\extracolsep{\fill}}llrrrrrr@{}}\toprule
& & \multicolumn{2}{c}{Cost (thousands)} & & \multicolumn{3}{c}{Time (s)}\\\cmidrule(lr){3-4}\cmidrule(lr){6-8}Graph & Benefit & Lazy & Gurobi & Excess (\%) & Greedy & Lazy & Gurobi\\\midrule
as-22july06 & Degree & 404.11 & 397.40 & 1.69 & $5.80$ & $0.021\,\pm\,0.0002$ & $0.888$\\
 & Reverse & 890.06 & 888.35 & 0.193 & $8.33$ & $0.021\,\pm\,0.0005$ & $1.50$\\
\addlinespace[2pt]
luxembourg\_osm & Degree & 3,418.86 & 3,418.86 & 0 & $73.51$ & $0.038\,\pm\,0.0003$ & $1.93$\\
 & Reverse & 3,301.99 & 3,301.97 & $<0.01$ & $78.37$ & $0.046\,\pm\,0.0005$ & $9.03$\\
\addlinespace[2pt]
astro-ph & Degree & 126.28 & 120.84 & 4.51 & $12.66$ & $0.033\,\pm\,0.0008$ & $4.74$\\
 & Reverse & 515.24 & 504.74 & 2.08 & $23.49$ & $0.027\,\pm\,0.0002$ & $4.69$\\
\addlinespace[2pt]
Reuters911 & Degree & 28.83 & 26.85 & 7.40 & $8.48$ & $0.041\,\pm\,0.0003$ & $2.09$\\
 & Reverse & 597.90 & 582.15 & 2.71 & $27.39$ & $0.053\,\pm\,0.0011$ & $2.86$\\
\addlinespace[2pt]
cond-mat-2005 & Degree & 702.13 & 675.56 & 3.93 & $59.24$ & $0.085\,\pm\,0.0010$ & $11.95$\\
 & Reverse & 1,583.23 & 1,562.29 & 1.34 & $82.98$ & $0.087\,\pm\,0.0009$ & $6.79$\\
\addlinespace[2pt]
email-Enron & Degree & 231.24 & 219.60 & 5.30 & $29.04$ & $0.094\,\pm\,0.0017$ & $6.15$\\
 & Reverse & 1,366.34 & 1,353.67 & 0.936 & $65.89$ & $0.093\,\pm\,0.0007$ & $5.34$\\
\addlinespace[2pt]
delaunay\_n16 & Degree & 3,580.46 & 3,575.59 & 0.136 & $166.44$ & $0.094\,\pm\,0.0019$ & $7.62$\\
 & Reverse & 3,927.80 & 3,925.12 & 0.068 & $171.18$ & $0.064\,\pm\,0.0005$ & $14.68$\\
\addlinespace[2pt]
turon\_m & Degree & 7,468.75 & 7,441.94 & 0.360 & $1,815.15$ & $0.699\,\pm\,0.018$ & $70.95$\\
 & Reverse & 9,545.55 & 9,524.88 & 0.217 & $1,698.08$ & $0.465\,\pm\,0.0069$ & $22.87$\\
\addlinespace[2pt]
gas\_sensor & Degree & 1,105.93 & 1,099.72 & 0.565 & $696.45$ & $0.499\,\pm\,0.010$ & $249.67$\\
 & Reverse & 1,175.34 & 1,169.74 & 0.479 & $690.03$ & $0.392\,\pm\,0.011$ & $228.06$\\
\addlinespace[2pt]
com-DBLP & Degree & 6,782.79 & -- & -- & -- & $1.03\,\pm\,0.043$ & --\\
 & Reverse & 12,838.70 & -- & -- & -- & $1.25\,\pm\,0.040$ & --\\
\addlinespace[2pt]
\bottomrule\end{tabular*}
\end{table*}

%% file: appendix_parekh_rounding.tex
\subsection{Parekh's LP rounding}
\label{app:rounding}

Parekh's result converts an optimal basic LP solution into an integral edge set~\cite{parekh2008partial}, which our implementation follows. We also use a dynamic program to choose the least-cost
option whenever the construction permits several ways to round a fractional component.

\paragraph{Starting from the LP solution.}
Let $(x,z)$ be an optimal basic solution of the LP in
Section~\ref{sec:gpec}. Recall that $x_e$ is the fractional amount of
edge $e$, while $z_v$ is the fraction by which vertex $v$ is allowed to
remain uncovered. We define
\[
F=\{e\in E:x_e=1\},\qquad
E_f=\{e\in E:0<x_e<1\}.
\]
Every edge in $F$ is retained. The only remaining decision concerns the
fractional edges in $E_f$ and the vertices whose uncovered variables are
fractional.

Let
\[
Z_1=\{v\in V:z_v=1\},
\qquad
P=\{v\in V:0<z_v<1\}.
\]
Vertices in $Z_1$ may remain uncovered. Parekh's characterization of a
basic solution implies that $|P|\leq2$. We can therefore enumerate the
at most four ways of rounding the variables associated with $P$.

For an assignment $\eta\in\{0,1\}^{P}$, let
\[
U_\eta=Z_1\cup\{v\in P:\eta_v=1\}.
\]
The set $U_\eta$ contains the vertices that are allowed to remain
uncovered. They may still receive selected edges, but the rounded
solution is not required to cover them. The assignment is admissible
when
\begin{equation}
\sum_{v\in U_\eta}b_v
\leq
\sum_{v\in V}b_v-Q.
\label{eq:parekh-uncovered-budget}
\end{equation}
Every
vertex outside $U_\eta$ must be covered.

\paragraph{Structure of the fractional edges.}
Parekh represents each variable $z_v$ as an edge from $v$ to an
auxiliary vertex that represents the quota constraint. The fractional
support of a basic solution then has a restricted structure. After the
auxiliary vertex is removed, every component of $(V,E_f)$ is a tree or
contains one cycle. A component that does not contain a vertex of $P$
is an odd cycle whose edges have value $1/2$. Components that meet $P$
are the parts affected by the quota decision.

Only vertices in $P$ can request a repair edge. These are the vertices
whose $z_v$ values were fractional in the basic LP solution. For
$v\in P$, let
$
e_v^\star\in\arg\min_{e\in\delta(v)}c_e
$
be a cheapest edge incident to $v$. Define the repair charge by
\[
\kappa_v=
\begin{cases}
c_{e_v^\star}, & v\in P,\\
+\infty, & v\notin P.
\end{cases}
\]
A repair edge selected for $v$ also covers its other endpoint.

\begin{algorithm}[t]
\caption{Parekh LP rounding as implemented}
\label{alg:parekh-rounding}
\small
\begin{algorithmic}[1]
\Require Graph $G$, benefits $b$, quota $Q$, and basic LP optimum $(x,z)$
\State Form $F$, $E_f$, $Z_1$, and $P$, and compute $\kappa$
\State Find the components $\mathcal K$ of $(V,E_f)$
\State $S^\star\gets\bot$ and $c(S^\star)\gets+\infty$
\For{each $\eta\in\{0,1\}^{P}$ satisfying
       \eqref{eq:parekh-uncovered-budget}}
    \State $S_\eta\gets F$
    \For{each $K\in\mathcal K$}
        \If{$K$ is a tree}
            \State $(Y_K,\ell_K)\gets
            \operatorname{TreeDP}(K,U_\eta,F,\varnothing,\kappa)$
        \Else
            \State Choose a cycle edge $e$ and let $T\gets K-e$
            \State $(Y_0,\ell_0)\gets
            \operatorname{TreeDP}(T,U_\eta,F,\varnothing,\kappa)$
            \State $(Y_1,\ell_1)\gets
            \operatorname{TreeDP}(T,U_\eta,F,\{e\},\kappa)$
            \State $(Y_1,\ell_1)\gets(Y_1\cup\{e\},\ell_1+c_e)$
            \State Keep the pair with smaller charge as $(Y_K,\ell_K)$
        \EndIf
        \If{$\ell_K=+\infty$}
            \State Discard $\eta$ and continue with the next assignment
        \EndIf
        \State $S_\eta\gets S_\eta\cup Y_K$
    \EndFor
    \State Remove duplicate edges from $S_\eta$
    \State Recompute the cost and covered benefit of $S_\eta$
    \If{$S_\eta$ meets the quota and $c(S_\eta)<c(S^\star)$}
        \State $S^\star\gets S_\eta$
    \EndIf
\EndFor
\State \Return $S^\star$
\end{algorithmic}
\end{algorithm}

For a component containing one cycle, the algorithm removes an arbitrary
cycle edge $e$. This leaves a tree. It then considers both possibilities:
$e$ is excluded, or $e$ is selected. These two cases include every
possible rounded solution of the original component.

\paragraph{The tree dynamic program.}
We now define the $\operatorname{TreeDP}$ procedure used in
Algorithm~\ref{alg:parekh-rounding}. Root the input tree at an arbitrary
vertex $\rho$. The set $J$ is empty for an ordinary tree. For a
unicyclic component, $J$ is either empty or contains the removed cycle
edge when that edge is selected.

For each vertex $v$, define
\[
q_v=
\mathbf 1
\left\{
v\notin U_\eta
\ \text{and}\
\deg_{F\cup J}(v)=0
\right\}.
\]
Thus, $q_v=1$ precisely when $v$ still has to be covered by the tree
solution. A vertex has $q_v=0$ when it may remain uncovered or is
already covered by an edge in $F\cup J$.

The state
$
D_v(p),\qquad p\in\{0,1\},
$
is the minimum charge in the subtree rooted at $v$. The value $p=1$
means that the edge joining $v$ to its parent is selected. The cost of
that parent edge is charged at the parent, so it is not included in
$D_v(p)$.

Suppose that the children of $v$ are
$u_1,\ldots,u_k$. While processing these children, we maintain two
values:
\[
A_{v,i}(h),\qquad h\in\{0,1\}.
\]
Here, $i$ is the number of children already processed, and $h=1$ means
that at least one selected child edge covers $v$. Before any child is
processed,
\[
A_{v,0}(0)=0,
\qquad
A_{v,0}(1)=+\infty.
\]

For child $u_i$, let $t=1$ mean that edge $vu_i$ is selected. Selecting
this edge adds its cost, covers $v$, and tells the child's dynamic
program that its parent edge is present. The update is
\begin{equation}
A_{v,i}(h')
=
\min_{\substack{h,t\in\{0,1\}\\h\lor t=h'}}
\left\{
A_{v,i-1}(h)
+D_{u_i}(t)
+t\,c_{vu_i}
\right\}.
\label{eq:parekh-child-update}
\end{equation}

After all children have been processed, $v$ is covered if its parent
edge is selected or at least one child edge is selected. If $q_v=1$
and neither is selected, the DP can use $e_v^\star$ when $v\in P$.
For $v\notin P$, that state is infeasible. Define
\[
R_v(p,h)=
\begin{cases}
0, & q_v=0\ \text{or}\ p\lor h=1,\\
\kappa_v, & \text{otherwise}.
\end{cases}
\]
The final recurrence at $v$ is
\begin{equation}
D_v(p)
=
\min_{h\in\{0,1\}}
\left\{
A_{v,k}(h)+R_v(p,h)
\right\}.
\label{eq:parekh-tree-recurrence}
\end{equation}
The value of the tree solution is $D_\rho(0)$ because the root has no
parent edge. Backtracking through
\eqref{eq:parekh-child-update}--\eqref{eq:parekh-tree-recurrence}
recovers the selected tree edges. Whenever the chosen state pays
$\kappa_v$, we also add $e_v^\star$.

A value of $+\infty$ means that the corresponding state cannot cover
all required vertices.

\paragraph{Cost accounting and running time.}
The dynamic program charges an augmentation edge whenever it is used.
The same original edge can be requested at both endpoints or in two
local decisions. After backtracking, we take the union of all selected
edges and pay for each edge once. The actual cost can therefore be
smaller than the dynamic-programming charge, but never larger.

For every admissible assignment $\eta$, we recompute
\[
c(S_\eta)=\sum_{e\in S_\eta}c_e
\]
and
\[
B(S_\eta)
=
\sum_{v\in V}
b_v\mathbf 1\{\deg_{S_\eta}(v)>0\}.
\]
We retain only solutions satisfying $B(S_\eta)\geq Q$ and return the
least-cost one.

There are at most four assignments of the fractional $z_v$ variables.
The tree dynamic program stores two parent states and two child-coverage
states. Each tree edge is processed a constant number of times. A
unicyclic component requires two tree runs. The rounding step is
therefore linear in the size of the fractional support once the basic
LP solution is available.

\begin{proposition}
\label{prop:parekh-bound}
Let $(x,z)$ be an optimal basic solution of the GPEC relaxation, with
\[
L=\sum_{e\in E} c_e x_e
\qquad\text{and}\qquad
C=\max_{v\in V}\min_{e\in\delta(v)} c_e.
\]
Then Algorithm~C.1 returns a feasible solution $S^\star$ satisfying
\[
c(S^\star)\le \frac{4}{3}L+C.
\]
\end{proposition}

\begin{proof}
Consider the admissible assignment used in Parekh's
rounding~\cite{parekh2008partial}. Algorithm~\ref{alg:parekh-rounding}
considers this assignment and permits the same component choices, using
fractional-support edges and repairs at vertices in $P$. The DP minimizes
the charge in each component, so its total charge, including the fixed
edges $F$, is at most the charge of Parekh's construction, which is
bounded by $\frac{4}{3}L+C$.
The candidate covers all vertices outside $U_\eta$, so it meets the quota
by \eqref{eq:parekh-uncovered-budget}. The actual cost is at most the DP
charge because each edge is paid for only once in the final edge set.
The algorithm returns the cheapest feasible candidate, so
$c(S^\star)\leq \frac{4}{3}L+C$.
\end{proof}

%% file: appendix_settings.tex
\section{Graph Construction Detail Results}
\label{app:settings}

\subsection{Datasets and label partitions}
\label{app:class-data}
\input{tables/classification_splits}

For Cora, CiteSeer, PubMed, Actor, Digits, Dry Bean, Amazon Photo, Amazon
Computers, and Coauthor CS, approximately 40\% of vertices form the training
pool, 10\% form the validation set, and 50\% form the test set. Identical
feature rows remain in the same partition. PenDigits and Landsat retain their
supplied test rows; their remaining duplicate groups are split 80/20 between
the training pool and validation.

The seeds 4010--4014 control label sampling, model initialization, and
training randomness. All methods in a paired run receive the same labels and
model seed. The random-edge control uses one graph sample per dataset and size, with seed 2000.

\subsection{Feature preprocessing}
\label{app:class-preprocessing}
All methods share the same preprocessing. For neighbor search, each
nonzero text-feature row is normalized to unit $\ell_2$ norm. Euclidean
distance between the resulting rows induces the same neighbor ordering as
cosine similarity, which is appropriate for sparse text features. For
prediction, these rows are instead normalized to unit $\ell_1$ norm,
following the feature preprocessing used for citation-network
GCNs~\cite{kipf2017semi}. The Digits and PenDigits attributes lie in
$[0,16]$ and $[0,100]$, respectively, so we divide them by their documented
maximum values to map both datasets to $[0,1]$~\cite{pedregosa2011scikit,kellyuci}.
Dry Bean combines measurements with substantially different scales, including
pixel counts, lengths, ratios, and shape factors, while Landsat contains
measurements from different spectral bands~\cite{kellyuci}. We therefore
standardize each column of these datasets to prevent high-variance features
from dominating Euclidean distance. The means and standard deviations are
computed over the full unlabeled cohort. This uses no class labels and is
consistent with the transductive semi-supervised setting, in which all
vertices and their features are available during graph
construction~\cite{yang2016planetoid,kipf2017semi}.

If a candidate graph is disconnected, we find the closest feature pair
between each pair of components and add the pairs selected by a minimum
spanning tree on the components. These edges enter the candidate pool.

\subsection{Settings for the constant-benefit comparison}
\label{app:constant-settings}
The main classification comparison uses $b_v=1$ and
$f_v=\min\{F,d_P(v)\}$. Table~\ref{tab:constant-settings} gives the
configuration displayed for each dataset. ``Raw'' uses squared feature
distance. ``Local'' uses the locally scaled distance defined in
Section~\ref{sec:features}. Binary prediction gives every selected edge
weight one. Affinity prediction uses
$w_{uv}=\exp\{-\min(\widetilde d_{uv},50)\}$. For each dataset, we select the configuration reported in Table D.2 using validation accuracy only, test accuracy is not used during configuration selection.

\input{tables/constant_benefit_settings}

\subsection{Controlled comparison of vertex benefits}
\label{app:controlled-benefits}
We isolate the effect of the benefit function by retaining each dataset's
configuration from Table~\ref{tab:constant-settings} and changing only
$b_v$. We compare constant benefits, inverse candidate-degree benefits,
candidate-degree benefits, and reverse-degree benefits,
\[
\begin{aligned}
 b_v&\in\left\{1,\ \frac{1}{d_P(v)},\ d_P(v),\
 d_{P,\max}+1-d_P(v)\right\},\\
 d_{P,\max}&=\max_u d_P(u).
\end{aligned}
\]
Each configuration uses the same five label partitions and model seeds in
both training regimes. Table~\ref{tab:controlled-benefits} reports test
accuracy. Because $\alpha$ is fixed, changing $b_v$ can change the selected
edge count. Relative to constant benefits, inverse-degree, degree, and
reverse-degree benefits select 3.28\%, 1.52\%, and 2.07\% fewer edges on
average, respectively. The constant-benefit QbEC columns in
Tables~\ref{tab:constant-benefits} and~\ref{tab:constant-benefit-full} use
this same five-seed cohort.

\input{tables/controlled_benefit_ablation}

\subsection{Inverse-degree benefits, quota encoding, and matched graph sizes}
\label{app:class-matching}
\label{app:inverse-benefits}
The preceding experiment changes only the benefit function. This separate
study compares inverse-degree QbEC with $k$NN graphs at matched edge counts
and therefore also varies $F$ and, when needed, the quota. It uses
$b_v=1/d_P(v)$ and $f_v=\min\{F,d_P(v)\}$. It gives more weight to vertices with fewer
candidate neighbors and uses five paired runs under both semi-supervised
and full-training-pool settings.
We round $1/d_P(v)$ to nine decimal places, writing it as
$k_v/10^9$. Let $L$ be the least common multiple of the requirements. Each
of the first $f_v$ selected incidences at $v$ earns $k_vL/f_v$ integer
units, each worth $1/(L10^9)$ benefit. Every constructed graph is checked
against this encoded quota.

For each dataset and value of $F$, we first run QbEC with
$\alpha=0.75$ and denote its edge count by $m_0$. We then choose integer
values of $k$ for union and mutual $k$NN so that all three constructed
graphs have similar numbers of edges. We consider a comparison matched when
the largest graph has at most $5\%$ more edges than the smallest. Because
$k$NN edge counts change only at integer values of $k$, an acceptable match
does not always exist at exactly $m_0$. In that case, we vary the QbEC quota
near $\alpha=0.75$ and search again. We choose the valid comparison whose
QbEC edge count is closest to $m_0$, breaking ties in favor of the smallest
difference among the three graph sizes.

We rerun QbEC at the selected quota and verify its realized edge count,
since the treatment of the final marginal gain can change the result by one
edge. Labels, validation accuracy, and test accuracy are never used to
select the quota, $F$, or the $k$NN ranks.
The entire set of values is reported in \ref{tab:settings}. Every reported comparison satisfies the
$5\%$ edge-matching condition.
\input{tables/selected_settings}

\subsection{Results at every matched graph size}
\label{app:class-results}
\input{tables/inverse_all_subset}
\input{tables/inverse_all_full}
Tables~\ref{tab:inverse-all-subset} and~\ref{tab:inverse-all-full}
report all forty edge-matched configurations for the semi-supervised and
full-training-pool settings, respectively. Each row compares QbEC, $k$NN,
mutual $k$NN, and a random graph at one dataset-specific value of $F$.
Within each row, the largest graph has at most 5\% more edges than the
smallest. Each accuracy is the mean test accuracy plus or minus the sample
standard deviation over five runs with paired label partitions and model
seeds. The MLP result is repeated for every value of $F$ within a dataset
because the MLP does not use a graph. Bold marks the method with the highest
unrounded mean test accuracy in each row.

%% file: tables/classification_splits.tex
\begin{table*}[!t]
\centering\small\setlength{\tabcolsep}{3pt}
\caption{Dataset sizes and label partitions.}
\label{tab:classification-splits}
\begin{tabular*}{\textwidth}{@{\extracolsep{\fill}}lrrrrr@{}}
\toprule
Dataset & Vertices & Subset training & Full training & Validation & Test\\\midrule
Cora & 2,708 & 140 & 1,083 & 271 & 1,354\\[2pt]
CiteSeer & 3,327 & 120 & 1,332 & 332 & 1,663\\[2pt]
PubMed & 19,717 & 60 & 7,887 & 1,972 & 9,858\\[2pt]
Actor & 7,600 & 100 & 3,040 & 760 & 3,800\\[2pt]
Digits & 1,797 & 200 & 718 & 180 & 899\\[2pt]
Dry Bean & 13,611 & 140 & 5,445 & 1,361 & 6,805\\[2pt]
Cornell & 183 & 42--43 & 87 & 59 & 37\\[2pt]
Texas & 183 & 42--43 & 87 & 59 & 37\\[2pt]
Wisconsin & 251 & 58--59 & 120 & 80 & 51\\[2pt]
Amazon Photo & 7,650 & 160 & 3,057 & 770 & 3,823\\[2pt]
Amazon Computers & 13,752 & 200 & 5,497 & 1,374 & 6,881\\[2pt]
Coauthor CS & 18,333 & 300 & 7,334 & 1,833 & 9,166\\[2pt]
PenDigits & 10,992 & 200 & 5,995 & 1,499 & 3,498\\[2pt]
Landsat & 6,435 & 120 & 3,548 & 887 & 2,000\\[2pt]
\bottomrule\end{tabular*}
\end{table*}

%% file: tables/constant_benefit_settings.tex
\begin{table*}[!t]
\centering\small\setlength{\tabcolsep}{3pt}
\caption{Configurations used in the constant-benefit comparison.}
\label{tab:constant-settings}
\begin{tabular*}{\textwidth}{@{\extracolsep{\fill}}lrrllll@{}}
\toprule
Dataset & $F$ & $\alpha$ & Cost & GCN weights & $k$/rank & Mutual $k$/rank\\\midrule
Cora & 8 & 1 & local & binary & 5/raw & 10/local\\
CiteSeer & 8 & 1 & local & binary & 6/local & 29/raw\\
PubMed & 4 & 1 & local & binary & 3/local & 6/local\\
Actor & 4 & 0.75 & local & binary & 2/local & 11/raw\\
Digits & 8 & 0.75 & local & binary & 5/raw & 10/raw\\
Dry Bean & 8 & 1 & local & binary & 7/local & 9/local\\
Cornell & 16 & 1 & raw & binary & 10/raw & 21/local\\
Texas & 8 & 1 & local & affinity & 6/local & 26/raw\\
Wisconsin & 8 & 1 & local & affinity & 6/local & 11/local\\
Amazon Photo & 8 & 0.75 & local & affinity & 4/local & 11/local\\
Amazon Computers & 8 & 1 & local & affinity & 6/local & 16/local\\
Coauthor CS & 8 & 1 & local & affinity & 5/raw & 12/local\\
PenDigits & 8 & 1 & local & binary & 7/local & 13/raw\\
Landsat & 8 & 1 & raw & binary & 7/local & 16/raw\\
\bottomrule\end{tabular*}
\end{table*}

%% file: tables/controlled_benefit_ablation.tex
\begin{table*}[!t]
\centering
\scriptsize
\setlength{\tabcolsep}{0.7pt}
\caption{Controlled comparison of vertex benefits. Every entry is mean $\pm$ sample standard deviation of test accuracy (\%) over the same five paired runs. Only $b_v$ changes within a dataset. Bold marks the highest mean in each training regime.}
\label{tab:controlled-benefits}
\begin{tabular*}{\textwidth}{@{\extracolsep{\fill}}lrrrrrrrr@{}}
\toprule
& \multicolumn{4}{c}{Semi-supervised} & \multicolumn{4}{c}{Full training pool}\\
\cmidrule(lr){2-5}\cmidrule(lr){6-9}
Dataset & $1$ & $1/d_P$ & $d_P$ & reverse & $1$ & $1/d_P$ & $d_P$ & reverse\\\midrule
Cora & $\mathbf{66.77\pm2.12}$ & $65.36\pm1.76$ & $65.18\pm1.52$ & $65.49\pm1.42$ & $\mathbf{76.23\pm0.22}$ & $73.40\pm0.19$ & $74.08\pm0.23$ & $73.94\pm0.27$\\
CiteSeer & $64.06\pm1.49$ & $62.45\pm1.62$ & $63.28\pm1.36$ & $\mathbf{64.13\pm1.42}$ & $70.14\pm0.08$ & $69.51\pm0.23$ & $69.54\pm0.19$ & $\mathbf{70.45\pm0.12}$\\
PubMed & $\mathbf{70.53\pm3.26}$ & $69.92\pm3.41$ & $69.70\pm3.97$ & $70.51\pm3.69$ & $\mathbf{82.84\pm0.11}$ & $82.65\pm0.04$ & $82.71\pm0.06$ & $82.48\pm0.03$\\
Actor & $26.78\pm1.35$ & $\mathbf{27.05\pm0.99}$ & $25.57\pm0.63$ & $25.69\pm0.97$ & $35.19\pm0.12$ & $35.03\pm0.18$ & $\mathbf{35.50\pm0.19}$ & $35.24\pm0.27$\\
Digits & $97.04\pm0.80$ & $\mathbf{97.17\pm0.93}$ & $96.24\pm0.74$ & $97.06\pm0.75$ & $\mathbf{98.91\pm0.24}$ & $98.51\pm0.10$ & $98.51\pm0.13$ & $98.69\pm0.12$\\
Dry Bean & $89.42\pm0.54$ & $89.49\pm0.66$ & $89.29\pm0.61$ & $\mathbf{89.50\pm0.64}$ & $93.28\pm0.07$ & $93.19\pm0.13$ & $\mathbf{93.37\pm0.03}$ & $93.27\pm0.07$\\
Cornell & $71.35\pm4.10$ & $70.27\pm4.27$ & $71.35\pm5.92$ & $\mathbf{72.43\pm5.20}$ & $71.89\pm4.10$ & $71.89\pm2.42$ & $72.43\pm5.20$ & $\mathbf{75.14\pm2.26}$\\
Texas & $\mathbf{77.30\pm4.91}$ & $75.68\pm7.15$ & $\mathbf{77.30\pm1.48}$ & $\mathbf{77.30\pm5.60}$ & $78.92\pm5.86$ & $77.84\pm3.52$ & $76.76\pm4.10$ & $\mathbf{82.16\pm3.63}$\\
Wisconsin & $\mathbf{82.35\pm5.37}$ & $78.82\pm4.68$ & $79.22\pm7.54$ & $79.22\pm4.51$ & $\mathbf{83.53\pm2.97}$ & $81.96\pm6.71$ & $83.14\pm4.51$ & $83.14\pm4.92$\\
Amazon Photo & $\mathbf{81.67\pm1.20}$ & $80.28\pm1.48$ & $81.61\pm1.03$ & $81.14\pm1.25$ & $80.78\pm0.11$ & $79.26\pm0.08$ & $\mathbf{82.48\pm0.14}$ & $80.32\pm0.12$\\
Amazon Computers & $72.99\pm1.50$ & $72.88\pm1.53$ & $72.08\pm2.23$ & $\mathbf{73.13\pm1.76}$ & $68.65\pm0.27$ & $68.40\pm0.23$ & $68.65\pm0.25$ & $\mathbf{68.71\pm0.24}$\\
Coauthor CS & $91.55\pm0.24$ & $91.27\pm0.22$ & $91.35\pm0.39$ & $\mathbf{91.57\pm0.22}$ & $\mathbf{92.52\pm0.06}$ & $92.18\pm0.04$ & $92.21\pm0.04$ & $92.46\pm0.04$\\
PenDigits & $\mathbf{92.66\pm1.00}$ & $92.62\pm1.05$ & $92.60\pm0.85$ & $92.60\pm1.06$ & $96.93\pm0.06$ & $96.98\pm0.10$ & $96.86\pm0.13$ & $\mathbf{97.02\pm0.12}$\\
Landsat & $83.07\pm1.02$ & $83.22\pm1.15$ & $\mathbf{83.50\pm1.15}$ & $83.30\pm1.25$ & $\mathbf{91.71\pm0.16}$ & $91.60\pm0.20$ & $91.46\pm0.17$ & $91.51\pm0.16$\\
\midrule
Macro average & $\mathbf{76.25}$ & $75.46$ & $75.59$ & $75.93$ & $80.11$ & $79.46$ & $79.83$ & $\mathbf{80.32}$\\
\bottomrule
\end{tabular*}
\end{table*}

%% file: tables/selected_settings.tex
\begin{table*}[!t]
\centering
\small
\setlength{\tabcolsep}{2pt}
\caption{Construction settings and undirected edge counts.}
\label{tab:settings}
\begin{tabular*}{\textwidth}{@{\extracolsep{\fill}}lrrrrrrr@{}}
\toprule
Dataset & $F$ & $\alpha$ & QbEC edges & $k$nn edges & Mutual $k$nn edges & $k$ & Mutual $k$ \\
\midrule
Cora & 4 & 0.861672 & 4,265 & 4,328 & 4,478 & 2 & 7 \\
Cora & 8 & 0.708995 & 6,712 & 6,393 & 6,598 & 3 & 10 \\
Cora & 16 & 0.750074 & 14,304 & 14,478 & 14,297 & 7 & 20 \\
CiteSeer & 4 & 0.781465 & 4,659 & 4,891 & 4,784 & 2 & 5 \\
CiteSeer & 8 & 0.793209 & 9,444 & 9,465 & 9,916 & 4 & 10 \\
CiteSeer & 16 & 0.756122 & 17,769 & 18,657 & 18,096 & 8 & 18 \\
PubMed & 4 & 0.862340 & 32,143 & 33,750 & 32,840 & 2 & 9 \\
PubMed & 8 & 0.710060 & 52,454 & 49,957 & 50,695 & 3 & 13 \\
PubMed & 16 & 0.750013 & 110,716 & 113,536 & 111,778 & 7 & 25 \\
Actor & 4 & 0.782972 & 12,949 & 13,269 & 13,596 & 2 & 13 \\
Actor & 8 & 0.750971 & 25,178 & 26,436 & 25,386 & 4 & 24 \\
Actor & 16 & 0.750027 & 51,200 & 52,515 & 50,600 & 8 & 41 \\
Digits & 4 & 0.750410 & 2,730 & 2,679 & 2,676 & 2 & 5 \\
Digits & 8 & 0.725234 & 5,297 & 5,114 & 5,045 & 4 & 9 \\
Digits & 16 & 0.750087 & 11,039 & 11,128 & 11,147 & 9 & 19 \\
Dry Bean & 8 & 0.790042 & 44,184 & 46,393 & 45,082 & 5 & 10 \\
Dry Bean & 16 & 0.750014 & 83,916 & 82,041 & 82,319 & 9 & 18 \\
Cornell & 8 & 0.750554 & 475 & 468 & 479 & 3 & 15 \\
Cornell & 16 & 0.750051 & 957 & 928 & 914 & 6 & 26 \\
Texas & 4 & 0.554587 & 170 & 166 & 162 & 1 & 7 \\
Texas & 8 & 0.758974 & 475 & 486 & 498 & 3 & 18 \\
Texas & 16 & 0.750785 & 952 & 966 & 955 & 6 & 30 \\
Wisconsin & 4 & 0.528011 & 233 & 222 & 229 & 1 & 6 \\
Wisconsin & 8 & 0.751905 & 669 & 640 & 658 & 3 & 15 \\
Wisconsin & 16 & 0.744779 & 1,340 & 1,277 & 1,330 & 6 & 27 \\
Amazon Photo & 4 & 0.460838 & 7,822 & 7,618 & 7,450 & 1 & 41 \\
Amazon Photo & 8 & 0.871016 & 30,251 & 30,509 & 31,763 & 4 & 47 \\
Amazon Photo & 16 & 0.750013 & 54,438 & 53,398 & 53,823 & 7 & 55 \\
Amazon Computers & 4 & 0.470822 & 14,281 & 13,667 & 13,601 & 1 & 41 \\
Amazon Computers & 8 & 0.716758 & 41,798 & 41,021 & 39,808 & 3 & 44 \\
Amazon Computers & 16 & 0.750004 & 94,028 & 95,842 & 96,555 & 7 & 54 \\
Coauthor CS & 4 & 0.826081 & 28,317 & 29,732 & 28,693 & 2 & 10 \\
Coauthor CS & 8 & 0.692617 & 47,330 & 45,077 & 46,136 & 3 & 16 \\
Coauthor CS & 16 & 0.750018 & 103,568 & 107,769 & 108,010 & 7 & 35 \\
PenDigits & 4 & 0.737282 & 16,829 & 16,028 & 16,571 & 2 & 5 \\
PenDigits & 8 & 0.711995 & 32,529 & 30,980 & 31,361 & 4 & 9 \\
PenDigits & 16 & 0.750003 & 68,580 & 67,567 & 68,326 & 9 & 19 \\
Landsat & 4 & 0.750136 & 10,058 & 10,027 & 9,825 & 2 & 6 \\
Landsat & 8 & 0.750044 & 20,168 & 19,470 & 20,279 & 4 & 12 \\
Landsat & 16 & 0.753788 & 40,734 & 42,770 & 42,693 & 9 & 25 \\
\bottomrule
\end{tabular*}
\end{table*}

%% file: tables/inverse_all_subset.tex
\begin{table*}[!t]
\centering\small\setlength{\tabcolsep}{3pt}
\caption{Semi-supervised test accuracy across all graph sizes.}
\label{tab:inverse-all-subset}
\begin{tabular*}{\textwidth}{@{\extracolsep{\fill}}lrrrrrr@{}}
\toprule
Dataset & $F$ & MLP & QbEC & $k$NN & Mutual $k$NN & Random\\\midrule
Cora & 4 & $58.83\pm1.91$ & $\mathbf{62.75\pm0.95}$ & $62.25\pm1.45$ & $62.33\pm0.64$ & $54.31\pm2.13$\\
Cora & 8 & $58.83\pm1.91$ & $\mathbf{65.41\pm1.47}$ & $63.96\pm1.59$ & $64.02\pm0.98$ & $55.52\pm1.81$\\
Cora & 16 & $58.83\pm1.91$ & $\mathbf{66.71\pm1.74}$ & $65.48\pm1.83$ & $65.61\pm1.09$ & $60.61\pm1.39$\\
\addlinespace[2pt]
CiteSeer & 4 & $54.60\pm2.10$ & $60.58\pm0.42$ & $61.56\pm1.68$ & $\mathbf{61.59\pm1.86}$ & $55.05\pm1.28$\\
CiteSeer & 8 & $54.60\pm2.10$ & $61.36\pm2.35$ & $62.96\pm1.96$ & $\mathbf{63.44\pm1.66}$ & $58.05\pm0.63$\\
CiteSeer & 16 & $54.60\pm2.10$ & $64.02\pm1.63$ & $63.98\pm1.50$ & $\mathbf{64.22\pm1.80}$ & $60.90\pm0.66$\\
\addlinespace[2pt]
PubMed & 4 & $68.58\pm1.97$ & $69.86\pm3.49$ & $\mathbf{70.19\pm2.84}$ & $69.19\pm3.14$ & $67.74\pm4.16$\\
PubMed & 8 & $68.58\pm1.97$ & $69.99\pm3.34$ & $\mathbf{70.15\pm3.07}$ & $69.18\pm3.12$ & $68.32\pm4.13$\\
PubMed & 16 & $68.58\pm1.97$ & $\mathbf{70.19\pm3.34}$ & $69.85\pm3.30$ & $69.31\pm3.46$ & $69.25\pm3.78$\\
\addlinespace[2pt]
Actor & 4 & $\mathbf{26.35\pm1.24}$ & $25.21\pm0.88$ & $23.58\pm1.26$ & $25.44\pm0.57$ & $22.09\pm2.70$\\
Actor & 8 & $\mathbf{26.35\pm1.24}$ & $24.56\pm0.81$ & $22.85\pm1.79$ & $25.32\pm1.15$ & $17.47\pm4.08$\\
Actor & 16 & $\mathbf{26.35\pm1.24}$ & $24.51\pm1.62$ & $21.47\pm2.41$ & $25.51\pm2.09$ & $19.87\pm3.58$\\
\addlinespace[2pt]
Digits & 4 & $93.62\pm0.79$ & $96.06\pm0.45$ & $\mathbf{96.24\pm0.43}$ & $95.95\pm0.82$ & $92.10\pm0.59$\\
Digits & 8 & $93.62\pm0.79$ & $96.31\pm0.85$ & $\mathbf{97.00\pm0.59}$ & $96.24\pm1.13$ & $93.15\pm0.54$\\
Digits & 16 & $93.62\pm0.79$ & $\mathbf{96.89\pm0.87}$ & $\mathbf{96.89\pm0.73}$ & $96.82\pm1.11$ & $93.70\pm0.62$\\
\addlinespace[2pt]
Dry Bean & 8 & $89.17\pm0.60$ & $89.19\pm0.52$ & $\mathbf{89.48\pm0.69}$ & $89.15\pm0.77$ & $89.29\pm0.62$\\
Dry Bean & 16 & $89.17\pm0.60$ & $89.27\pm0.60$ & $89.53\pm0.76$ & $89.32\pm0.67$ & $\mathbf{89.71\pm0.85}$\\
\addlinespace[2pt]
Cornell & 8 & $68.11\pm6.16$ & $\mathbf{70.81\pm3.52}$ & $\mathbf{70.81\pm7.50}$ & $69.19\pm5.27$ & $60.54\pm5.27$\\
Cornell & 16 & $68.11\pm6.16$ & $71.89\pm4.10$ & $\mathbf{72.43\pm7.00}$ & $68.11\pm5.86$ & $65.41\pm6.16$\\
\addlinespace[2pt]
Texas & 4 & $74.59\pm5.60$ & $\mathbf{82.16\pm6.78}$ & $72.43\pm4.83$ & $76.22\pm6.16$ & $63.78\pm5.60$\\
Texas & 8 & $74.59\pm5.60$ & $\mathbf{79.46\pm4.52}$ & $69.73\pm3.52$ & $78.38\pm4.27$ & $70.81\pm3.52$\\
Texas & 16 & $\mathbf{74.59\pm5.60}$ & $72.43\pm5.86$ & $71.35\pm5.60$ & $74.05\pm4.10$ & $67.57\pm6.04$\\
\addlinespace[2pt]
Wisconsin & 4 & $\mathbf{82.75\pm3.77}$ & $76.47\pm3.67$ & $77.65\pm4.51$ & $77.25\pm4.07$ & $67.45\pm6.29$\\
Wisconsin & 8 & $\mathbf{82.75\pm3.77}$ & $77.65\pm5.30$ & $78.43\pm6.65$ & $77.65\pm2.97$ & $75.29\pm5.30$\\
Wisconsin & 16 & $\mathbf{82.75\pm3.77}$ & $78.43\pm6.65$ & $79.61\pm4.07$ & $78.82\pm6.11$ & $72.16\pm7.12$\\
\addlinespace[2pt]
Amazon Photo & 4 & $76.71\pm2.01$ & $\mathbf{79.07\pm0.96}$ & $78.52\pm1.30$ & $77.44\pm0.78$ & $71.08\pm1.60$\\
Amazon Photo & 8 & $76.71\pm2.01$ & $80.12\pm0.87$ & $78.55\pm2.23$ & $\mathbf{80.52\pm0.42}$ & $67.72\pm4.08$\\
Amazon Photo & 16 & $76.71\pm2.01$ & $\mathbf{79.15\pm1.47}$ & $76.92\pm2.35$ & $78.68\pm1.28$ & $66.79\pm3.72$\\
\addlinespace[2pt]
Amazon Computers & 4 & $65.79\pm1.58$ & $67.37\pm1.54$ & $67.15\pm1.29$ & $\mathbf{68.12\pm1.24}$ & $61.01\pm1.22$\\
Amazon Computers & 8 & $65.79\pm1.58$ & $68.44\pm2.40$ & $68.18\pm3.14$ & $\mathbf{71.15\pm1.23}$ & $61.46\pm1.92$\\
Amazon Computers & 16 & $65.79\pm1.58$ & $66.72\pm2.94$ & $67.16\pm2.84$ & $\mathbf{67.33\pm1.50}$ & $59.85\pm2.77$\\
\addlinespace[2pt]
Coauthor CS & 4 & $88.81\pm0.41$ & $\mathbf{91.18\pm0.27}$ & $90.29\pm0.29$ & $90.85\pm0.54$ & $87.55\pm0.37$\\
Coauthor CS & 8 & $88.81\pm0.41$ & $\mathbf{91.20\pm0.22}$ & $90.55\pm0.38$ & $90.86\pm0.39$ & $88.00\pm0.40$\\
Coauthor CS & 16 & $88.81\pm0.41$ & $\mathbf{91.37\pm0.35}$ & $90.36\pm0.48$ & $91.12\pm0.15$ & $88.98\pm0.46$\\
\addlinespace[2pt]
PenDigits & 4 & $89.59\pm1.29$ & $91.26\pm0.90$ & $\mathbf{91.81\pm0.98}$ & $91.50\pm0.72$ & $90.67\pm1.91$\\
PenDigits & 8 & $89.59\pm1.29$ & $91.26\pm1.48$ & $92.31\pm1.02$ & $91.85\pm0.96$ & $\mathbf{92.70\pm0.62}$\\
PenDigits & 16 & $89.59\pm1.29$ & $92.40\pm1.04$ & $92.94\pm1.03$ & $92.37\pm1.41$ & $\mathbf{93.17\pm0.60}$\\
\addlinespace[2pt]
Landsat & 4 & $83.05\pm0.78$ & $83.03\pm1.16$ & $83.06\pm0.84$ & $\mathbf{83.20\pm1.19}$ & $82.56\pm1.02$\\
Landsat & 8 & $83.05\pm0.78$ & $82.78\pm0.92$ & $82.91\pm1.31$ & $\mathbf{83.36\pm0.85}$ & $83.34\pm1.08$\\
Landsat & 16 & $\mathbf{83.05\pm0.78}$ & $82.90\pm1.03$ & $82.85\pm1.05$ & $82.74\pm0.93$ & $82.80\pm0.87$\\
\bottomrule\end{tabular*}
\end{table*}

%% file: tables/inverse_all_full.tex
\begin{table*}[!t]
\centering\small\setlength{\tabcolsep}{3pt}
\caption{Full-training-pool test accuracy across all graph sizes.}
\label{tab:inverse-all-full}
\begin{tabular*}{\textwidth}{@{\extracolsep{\fill}}lrrrrrr@{}}
\toprule
Dataset & $F$ & MLP & QbEC & $k$NN & Mutual $k$NN & Random\\\midrule
Cora & 4 & $\mathbf{74.39\pm0.30}$ & $73.23\pm0.18$ & $73.12\pm0.23$ & $74.08\pm0.24$ & $62.30\pm0.19$\\
Cora & 8 & $74.39\pm0.30$ & $\mathbf{75.48\pm0.16}$ & $74.53\pm0.24$ & $74.71\pm0.21$ & $64.67\pm0.30$\\
Cora & 16 & $74.39\pm0.30$ & $73.80\pm0.29$ & $74.73\pm0.29$ & $\mathbf{74.87\pm0.25}$ & $68.63\pm0.26$\\
\addlinespace[2pt]
CiteSeer & 4 & $69.73\pm0.19$ & $70.27\pm0.03$ & $\mathbf{71.57\pm0.18}$ & $71.06\pm0.16$ & $62.47\pm0.17$\\
CiteSeer & 8 & $69.73\pm0.19$ & $70.74\pm0.26$ & $\mathbf{71.35\pm0.24}$ & $70.97\pm0.30$ & $64.28\pm0.13$\\
CiteSeer & 16 & $69.73\pm0.19$ & $70.23\pm0.32$ & $69.50\pm0.14$ & $\mathbf{70.27\pm0.18}$ & $67.14\pm0.07$\\
\addlinespace[2pt]
PubMed & 4 & $\mathbf{87.51\pm0.05}$ & $83.48\pm0.02$ & $82.96\pm0.06$ & $83.93\pm0.09$ & $80.52\pm0.07$\\
PubMed & 8 & $\mathbf{87.51\pm0.05}$ & $83.33\pm0.08$ & $82.33\pm0.07$ & $82.98\pm0.10$ & $80.04\pm0.08$\\
PubMed & 16 & $\mathbf{87.51\pm0.05}$ & $81.94\pm0.07$ & $80.96\pm0.02$ & $81.47\pm0.04$ & $79.13\pm0.04$\\
\addlinespace[2pt]
Actor & 4 & $\mathbf{35.69\pm0.45}$ & $35.37\pm0.39$ & $33.08\pm0.48$ & $35.58\pm0.33$ & $31.36\pm0.30$\\
Actor & 8 & $35.69\pm0.45$ & $34.62\pm0.43$ & $32.85\pm0.43$ & $\mathbf{36.47\pm0.23}$ & $30.95\pm0.26$\\
Actor & 16 & $\mathbf{35.69\pm0.45}$ & $33.81\pm0.32$ & $31.86\pm0.35$ & $35.06\pm0.11$ & $30.95\pm0.23$\\
\addlinespace[2pt]
Digits & 4 & $97.46\pm0.31$ & $98.51\pm0.10$ & $\mathbf{98.78\pm0.14}$ & $98.18\pm0.13$ & $94.71\pm0.34$\\
Digits & 8 & $97.46\pm0.31$ & $98.40\pm0.10$ & $\mathbf{98.51\pm0.10}$ & $98.13\pm0.12$ & $94.95\pm0.17$\\
Digits & 16 & $97.46\pm0.31$ & $98.58\pm0.18$ & $98.38\pm0.10$ & $\mathbf{98.89\pm0.14}$ & $96.28\pm0.23$\\
\addlinespace[2pt]
Dry Bean & 8 & $\mathbf{93.31\pm0.13}$ & $93.11\pm0.05$ & $93.14\pm0.07$ & $93.27\pm0.02$ & $92.73\pm0.05$\\
Dry Bean & 16 & $\mathbf{93.31\pm0.13}$ & $93.16\pm0.10$ & $93.01\pm0.08$ & $93.21\pm0.03$ & $92.92\pm0.07$\\
\addlinespace[2pt]
Cornell & 8 & $73.51\pm4.01$ & $70.27\pm4.27$ & $\mathbf{75.14\pm4.83}$ & $71.89\pm5.92$ & $62.70\pm6.16$\\
Cornell & 16 & $\mathbf{73.51\pm4.01}$ & $70.81\pm5.20$ & $72.43\pm3.52$ & $70.81\pm4.01$ & $65.95\pm4.10$\\
\addlinespace[2pt]
Texas & 4 & $82.16\pm4.91$ & $\mathbf{84.32\pm2.26}$ & $75.14\pm2.26$ & $81.08\pm4.27$ & $65.41\pm6.45$\\
Texas & 8 & $\mathbf{82.16\pm4.91}$ & $81.62\pm3.52$ & $75.14\pm2.26$ & $81.62\pm5.20$ & $71.89\pm4.10$\\
Texas & 16 & $\mathbf{82.16\pm4.91}$ & $76.76\pm6.78$ & $73.51\pm3.52$ & $80.00\pm4.10$ & $67.57\pm4.27$\\
\addlinespace[2pt]
Wisconsin & 4 & $\mathbf{85.88\pm3.22}$ & $79.61\pm3.56$ & $79.22\pm4.07$ & $81.96\pm2.15$ & $72.16\pm5.44$\\
Wisconsin & 8 & $\mathbf{85.88\pm3.22}$ & $81.96\pm5.44$ & $81.18\pm7.15$ & $80.78\pm2.56$ & $76.86\pm5.44$\\
Wisconsin & 16 & $\mathbf{85.88\pm3.22}$ & $81.96\pm4.68$ & $81.96\pm5.08$ & $83.14\pm1.75$ & $73.33\pm7.15$\\
\addlinespace[2pt]
Amazon Photo & 4 & $80.43\pm0.14$ & $\mathbf{80.59\pm0.16}$ & $79.62\pm0.17$ & $78.65\pm0.12$ & $74.20\pm0.23$\\
Amazon Photo & 8 & $\mathbf{80.43\pm0.14}$ & $79.22\pm0.19$ & $79.71\pm0.21$ & $79.38\pm0.19$ & $72.05\pm0.51$\\
Amazon Photo & 16 & $\mathbf{80.43\pm0.14}$ & $79.54\pm0.17$ & $79.49\pm0.20$ & $79.42\pm0.18$ & $71.13\pm0.44$\\
\addlinespace[2pt]
Amazon Computers & 4 & $67.81\pm0.58$ & $\mathbf{68.22\pm0.18}$ & $68.14\pm0.28$ & $66.98\pm0.13$ & $64.02\pm0.19$\\
Amazon Computers & 8 & $67.81\pm0.58$ & $67.73\pm0.10$ & $\mathbf{68.02\pm0.12}$ & $67.86\pm0.16$ & $62.25\pm0.18$\\
Amazon Computers & 16 & $\mathbf{67.81\pm0.58}$ & $67.41\pm0.15$ & $66.78\pm0.16$ & $67.63\pm0.11$ & $61.58\pm0.41$\\
\addlinespace[2pt]
Coauthor CS & 4 & $91.95\pm0.04$ & $\mathbf{92.49\pm0.03}$ & $92.26\pm0.02$ & $92.47\pm0.04$ & $88.86\pm0.04$\\
Coauthor CS & 8 & $91.95\pm0.04$ & $92.26\pm0.07$ & $92.06\pm0.06$ & $\mathbf{92.47\pm0.01}$ & $89.07\pm0.05$\\
Coauthor CS & 16 & $91.95\pm0.04$ & $91.88\pm0.07$ & $91.58\pm0.06$ & $\mathbf{92.03\pm0.01}$ & $89.59\pm0.06$\\
\addlinespace[2pt]
PenDigits & 4 & $96.21\pm0.08$ & $\mathbf{96.88\pm0.05}$ & $96.84\pm0.10$ & $96.79\pm0.10$ & $96.25\pm0.09$\\
PenDigits & 8 & $96.21\pm0.08$ & $96.93\pm0.09$ & $96.72\pm0.16$ & $\mathbf{96.96\pm0.06}$ & $96.84\pm0.07$\\
PenDigits & 16 & $96.21\pm0.08$ & $96.94\pm0.07$ & $97.04\pm0.04$ & $\mathbf{97.15\pm0.13}$ & $96.92\pm0.07$\\
\addlinespace[2pt]
Landsat & 4 & $90.03\pm0.33$ & $91.40\pm0.19$ & $91.22\pm0.17$ & $\mathbf{91.63\pm0.33}$ & $88.95\pm0.13$\\
Landsat & 8 & $90.03\pm0.33$ & $\mathbf{91.29\pm0.21}$ & $91.12\pm0.12$ & $91.20\pm0.09$ & $89.30\pm0.35$\\
Landsat & 16 & $90.03\pm0.33$ & $90.95\pm0.14$ & $90.77\pm0.13$ & $\mathbf{91.16\pm0.42}$ & $89.21\pm0.19$\\
\bottomrule\end{tabular*}
\end{table*}